\documentclass[aps,pre,reprint,superscriptaddress]{revtex4-2}

\usepackage{amsmath,amssymb,graphicx}
\usepackage{enumitem}
\usepackage{hyperref}
\hypersetup{colorlinks=true, linkcolor=red, citecolor=blue, urlcolor=blue}
\usepackage{amsbsy}
\usepackage{latexsym}
\usepackage{color}
\usepackage{xcolor}
\usepackage{graphicx}
\usepackage{psfrag}
\usepackage[normalem]{ulem}
\usepackage{bm}
\usepackage{lipsum}
\usepackage{color}
\usepackage{tikz}
\usepackage{float}
\usepackage{multirow}
\usepackage{placeins}
\usepackage{ulem}

\newcommand{\be}{\begin{equation}}
\newcommand{\ee}{\end{equation}}
\newcommand{\bea}{\begin{eqnarray}}
\newcommand{\eea}{\end{eqnarray}}

\newcommand{\comment}[1]{}

\begin{document}

%\title{\color{blue}Emergent Splay-Bend and Twist-Bend Order in Hierarchically Self-Assembled Patchy Ellipsoids}

%\title{\color{blue}Hierarchical Self-Assembly of Patchy Ellipsoids: From Bent-Core Units to Splay-Bend and Twist-Bend Order}

%\title{Patchy Ellipsoids as Architectural Building Blocks for Nematic, Splay-Bend, Twist Bend and Antiferroelectric Smectic Mesophases}

\title{Hierarchical Self-Assembly of Patchy Ellipsoids into Bent-Core Liquid Crystalline Mesophases in Two and Three Dimensions}

%\title{Patchy colloidal route driving phases of bent-core liquid crystals}

%\title{Liquid crystal analogs from self-assembled patchy colloids: Nematic, splay-bend and antiferroelectric smectic phases }

\author{Anuj Kumar Singh}
\email{anuj0630@gmail.com}
\affiliation{Tata Institute of Fundamental Research, 36/P, Gopanpally Village, Serilingampally Mandal, Ranga Reddy District, Hyderabad 500046, Telangana, India}

\author{Arunkumar Bupathy}
\email{abupathy@hiroshima-u.ac.jp}
\affiliation{International Institute for Sustainability with Knotted Chiral Meta Matter (WPI-SKCM$^2$), Hiroshima University, 1-3-1 Kagamiyama, Higashi-Hiroshima, Hiroshima 739-8531, Japan}

\author{Gerhard Kahl}
\email{gerhard.kahl@tuwien.ac.at}
\affiliation{Institut f\"{u}r Theoretische Physik, TU Wien, Wiedner Hauptstra{\ss}e 8-10, A-1040 Wien, Austria}

\author{Varsha Banerjee}
\email{varsha@physics.iitd.ac.in}
\affiliation{Department of Physics, Indian Institute of Technology, Hauz Khas, New Delhi 110016, India.}

\begin{abstract}
Bent-core liquid crystals exhibit remarkable modulated and chiral mesophases driven by molecular curvature and geometric frustration. Here, we investigate the hierarchical self-assembly of patchy ellipsoidal monomers interacting via anisotropic Gay-Berne potentials and surface patches across two ($d=2$) and three ($d=3$) spatial dimensions using molecular dynamics simulations. Directional patch-patch  attractions first organize monomers into stable bent-core dimers with tunable curvature controlled by the patch angle $\theta_2$. In $d=2$, varying the patch-patch interaction range $\alpha$ and patch placement $\theta_2$ drives transitions across disclinated nematic ($D_{\rm N}$), splay-bend smectic ($Sm_{\rm SB}$), antiferroelectric smectic ($AF\text{-}Sm$), and aster-dimer fluid states. In $d=3$, relaxing planar confinement enables chiral symmetry breaking governed by particle density: low densities ($\rho = 0.2$) promote cylindrical aggregates that stabilize the chiral twist-bend smectic ($Sm_{\rm TB}$) phase at $\theta_2 = 4^\circ$, while high densities ($\rho = 0.4$) yield planar slabs exhibiting hybrid twist-bend and splay-bend order. Our results demonstrate how simple geometric programming at the monomer scale choreographs complex chiral and modulated phases at the mesoscale.

\end{abstract}

\maketitle

%\section*{comments from GK}

%\begin{itemize}
%    \item I have made comments in \gk{blue}
%    \item throughout the angles of $\theta$ are presented in a mixed manner -- sometimes as $\theta = 2$ sometimes as $\theta= 2^{\rm o}$; this also applies to figures; can this please be unified (in particular in the figures9
%\end{itemize}
%%%%%%%%%%%%%%%%%%%%%%%%%%%%%%%%%%%%
\section{Introduction}

%{\color{red}\noindent 1. Twist bend to be replaced by TB after the first usage that also introduces the short form , similarly splay bend to be replaced by SB, bent core liquid crystals - BCLCs, molecular dynamics by MD, Gay--Bern as GB, etc. Check carefully. Also sometimes we are using - between two words and sometimes --. Do make this uniform.}\\

%{\color{red}2. Other changes as discussed on the phone. Add description to figures in the appendix}\\

%{\color{red} 3. Fig. 2(1)-(iv) depicts only part of the full morphology. Do mention this in the caption.  Since we show the full assembly for d=3, maybe we could provide a similar picture for the d=2 morphologies in the appendix? And mark the enlarged portions in corresponding morphologies? When done mention this in the text that the full morphologies are provided in the appendix.}\\

Decades of research have revealed a wide variety of phenomena in liquid crystals (LCs), driven by their unique combination of anisotropic elastic, rheological and electro-optical properties with the intrinsic ability to flow, reorganize and self-heal~\cite{De1993,Rey2002,Bisoyi2022,khoo2022}. Generally categorized into thermotropic and lyotropic systems, LCs exhibit phase behaviors governed by temperature in single-component systems or by constituent concentration in mixtures. In both cases, macroscopic mesophase behavior is intimately tied to molecular geometry, making predictive theoretical modeling a formidable challenge.

Of particular interest these days are bent-core liquid crystals (BCLCs), composed of molecules or particles with a distinct kink (V-shape) or continuous curvature (C-shape) that possess an additional polar orientation $\hat{p}$ orthogonal to the primary nematic director $\hat{n}$~\cite{Lubensky2002, Ros2005, Takezoe2006, Jakli2018}. BCLCs have attracted immense interest due to their unusual physical properties - such as giant flexoelectric responses and polar-driven electro-optical behaviors - positioning them as promising candidates for low-power photonic, electro-optical, and electromechanical devices \cite{Harden2006, Etxebarria2008, Gleeson2014, Harden2008}. Furthermore, while their building blocks are inherently achiral, BCLCs can spontaneously break mirror symmetry to form chiral nematic and smectic mesophases, as well as exotic twist-bend and splay-bend phases \cite{Tschierske2018, Sang2022, Kubala2022, Borshch2013}.

Parallel to molecular liquid crystals, soft-matter physics has focused on metamaterials and colloidal assemblies that recapitulate molecular architectures to engineer tailored artificial materials \cite{Bianchi2006, Bianchi2011, Wang2012}. Patchy particles (PPs) - nanoparticles or microparticles engineered with surface-anisotropic features such as patterned coatings, functionalized molecules, or DNA grafts - have emerged as a powerful paradigm for directional, bond-specific self-assembly \cite{SmallenburgLeibler_2013, Granick_2011, Pine_2012, Chakrabarti_2018, Pine_2020, Liedl_2024, Sulc_2024, karner2024anisotropic}. However, fine-tuning patch parameters experimentally to achieve mesoscopic metamaterials with desired architectures remains profoundly challenging. While computer simulations offer crucial predictive power, identifying computationally tractable PP models that remain experimentally relevant is a key obstacle. Consequently, many important fundamental questions regarding BCLCs remain unanswered. Importantly, theoretically predicted phase diagrams and mesophases have not yet been observed in experiments or simulations, and their non-equilibrium physics is largely unexplored \cite{Lubensky2002, Longa2009, Birdi2025}. This work addresses some of these gaps by establishing protocols for tailored colloidal assemblies that combine both surface-anisotropy and shape-anisotropy. Constructing colloidal analogs of curved or banana-shaped BCLCs using experimentally relevant patchy particle models, we aim to resolve these open questions and uncover novel self-assembled mesophases.

At elevated temperatures, bent-shaped molecules assemble into an isotropic fluid. Upon cooling, they transition into a uniaxial nematic phase characterized by long-range orientational order without positional order, mirroring calamitic (rod-like) liquid crystals. In this state, polar ordering remains disordered, and the local molecular orientation is defined by a director field $\hat{n}$ possessing head–tail inversion symmetry. In thermodynamic equilibrium, the director field remains spatially uniform ($\nabla \hat{n} = 0$). Any induced deformation of the director field leads to the emergence of polarization and vice-versa. This bidirectional coupling is known as flexoelectric coupling  \cite{Shamid2013}. Notably, the flexoelectric coefficient in BCLCs is found to be roughly three times larger than that of rod-like LCs, making them central to low-power electro-optical and electromechanical devices~\cite{Harden2006, Harden2008}.

The spontaneous director deformations tend to destabilize the uniform nematic state. A bend distortion, defined as $\mathbf{B} = \hat{n} \times (\nabla \times \hat{n})$, readily develops in bent-core (BC) geometries; yet, pure bend deformations cannot fill three-dimensional space without introducing defect structures~\cite{Meyer1976, Dozov2001, Szmigielski2023, Selinger2021}. The complete characterization of the deformed director field requires two additional fundamental modes: splay $\mathbf{S} = \hat{n}(\nabla \cdot \hat{n})$ and twist $\mathcal{T} = \hat{n} \cdot (\nabla \times \hat{n})$. The combination of polar ordering and these deformation modes gives rise to modulated twist–bend nematic ($N_{\rm TB}$) and splay–bend nematic ($N_{\rm SB}$), as originally predicted by Meyer~\cite{Meyer1976} and Dozov~\cite{Dozov2001}.

The modulated nematic phases can be better understood using the coarse-grained Landau free energy expressed in director gradients and polar order. It is written using the bend fields $\mathbf{B}$, splay $\mathbf{S}$, twist $\mathcal{T}$ and the polar order parameter $\mathbf{P}$, and is provided by \cite{Shamid2013, Binysh2020}:
\begin{equation}
\begin{aligned}
F ={}& \frac{1}{2}K_1 \mathbf{S}^2
+ \frac{1}{2}K_2 \mathcal{T}^2
+ \frac{1}{2}K_3 \mathbf{B}^2
- \lambda \mathbf{B}\cdot\mathbf{P} \\
+{}& \frac{1}{2}\mu'(T-T_0)\mathbf{P}^2
+ \frac{1}{2}\nu \mathbf{P}^4
+ \frac{1}{2}k(\nabla \mathbf{P}^2).
\end{aligned}
\label{Free}
\end{equation}
Here, the first three terms are the Oseen–Frank free energy, which is written for the conventional nematic phase of rod-like molecules, where $K_1$, $K_2$, and $K_3$ are elastic constants. The fourth term describes the coupling of polar order with the bend field; the fifth term is the packing energy, competing with entropic and electrostatic energies, with $T_c$ as the critical temperature below which modulated nematic phases arise; the sixth term depends on the magnitude of the polar order; and the last term is the gradient of polar order. 

%\gk{possibly the two equations below can be put as separate equations in the text; I always find it difficult to read longer mathematical relations in a text} {\color{magenta} Now, we have written equations separately.}] 
In the $N_{\rm TB}$ phase, the variations of the nematic and polar fields are \cite{Shamid2013}:
\begin{align}
\hat{n}(x) & = \sqrt{1-a^2}\,\hat{x}
+a\sin(q_tx)\,\hat{y}
+a\cos(q_tx)\,\hat{z},
\label{eq:n_director_0.2}
\\
\hat{p}(x) & = -p\cos(q_tx)\,\hat{y}
+p\sin(q_tx)\,\hat{z},
\label{eq:p_polarization_0.2}
\end{align}
where $a$ is the sine of the cone angle $\theta_0$ between the local director and the helical axis (considered to be parallel to the $x$-axis here), $p$ is the polarization amplitude, and $q_t$ is the wave vector associated with the director modulation, related to the helix pitch by $q_t=2\pi/\lambda_t$. For these fields, the $N_{\rm TB}$ phase is characterized by $\mathbf{B}, \mathcal{T} \neq 0$ and $\mathbf{S} = 0$, such that the director traces a three-dimensional conical helix with doubly degenerate handedness. In this phase, the $z$-component of the nematic field remains constant, whereas the two mutually orthogonal transverse components display oscillatory behavior with a relative phase shift of $\pi/2$. 

Analogously, for the $N_{\rm SB}$ phase, the nematic and polar fields are defined as \cite{Shamid2013}:
\begin{align}
\hat{n}(x) & = \cos\phi(x)\,\hat{x}
+\sin\phi(x)\,\hat{z},
\label{eq:n_director_0.4}
\\
\hat{p}(x) & = p\cos(q_sx)\left[
\frac{1}{2}\sin 2\phi(x)\,\hat{x}
-\cos\phi(x)\,\hat{z}
\right],
\label{eq:p_polarization_0.4}
\end{align}
where $\phi(x)=\alpha\sin(q_sx)$. Here, $p\cos(q_sx)$ represents the spatial variation of the polarization, with amplitude $p$, and $\alpha$ denotes the director modulation. $q_s$ is the modulation wave vector, related to the $N_{\rm SB}$ wavelength by $q_s=2\pi/\lambda_s$. Within this framework, the $N_{\rm SB}$ phase is characterized by $\mathbf{B}, \mathbf{S} \neq 0$ and $\mathcal{T} = 0$, corresponding to a configuration in which the director exhibits a periodic oscillation confined to a single plane. In this phase, the components of the director field within the splay plane oscillate periodically, whereas the component orthogonal to this plane remains constant.

Beyond BC molecules, the design of colloidal building blocks that promote hierarchical self-assembly provides a powerful and versatile platform for engineering complex BCLC mesophases \cite{Bianchi2006PRL, Bianchi2011, Pine_2012}. Such design methodologies aimed at realizing targeted crystalline metamaterials are of central importance for the fabrication of complex architectures, including DNA-based helices, photonic crystals, and a wide variety of liquid-crystalline phases \cite{Douglas2009,Fleming1999}. Colloidal analogs of bent molecules serve as coarse-grained models of chemical compounds, often constructed from anisotropic (elliptic) particles functionalized with surface patches that mediate directional, short-range interactions \cite{Li2020colloidal, Yang2018}. Such patchy building blocks bearing chemically or topologically distinct surface regions constitute a well-established platform for the design of soft materials. 

Building on this conceptual foundation, our recent work introduced a two-dimensional ($d=2$) patchy-colloid model that undergoes a two-stage hierarchical self-assembly process ~\cite{Singh2024}.  Ellipsoidal monomers initially associate through directional surface patches into rigid V-shaped units, which subsequently align into ordered BCLC phases through anisotropic Gay-Berne (GB) forces \cite{Gay1981}. %[\gk{possibly one can cite GB already here} {\color{magenta} We have now included reference 42}]. 
Molecular dynamics (MD) simulations delineated the $\rho$\text{-}$T$ state diagram, identifying isotropic, antiferroelectric smectic ($AF\text{-}Sm$), and arrested glass-like phases. Crucially, our findings demonstrated that patch placement strongly modulates the effective bend angle and phase behavior, leaving a vast landscape of candidate LC mesophases open for further systematic investigation.

In the present work, we systematically exploit this design principle by varying both patch position (effectively tuning the bending angle) and patch interaction ranges across two ($d=2$) and three ($d=3$) dimensions. In $d=2$, the resulting state diagrams provide regions of $AF\text{-}Sm$ order while revealing an unexpected disclinated nematic ($D_{\rm N}$) and splay bend smectic ($Sm_{\rm SB}$) phases - a surprising manifestation for V-shaped building blocks. Extending this approach to $d=3$ uncovers even richer physics, where self-assembled structures spontaneously condense into cylindrical and planar morphologies to minimize surface energy, echoing phenomena observed in Lennard-Jones and Stockmayer fluids~\cite{Singh2023accelerated, Singh2023phase, Singh2025}. Within these self-assembled domains, the spatial positioning of the patch dictates the internal arrangement of the BC and the stabilization of complex mesophases: (i) $\theta_2 = 2^\circ$ (bend angle $\approx 173^\circ$) generates nearly rod-shaped BC units that promote nematic ordering in both cylindrical and planar aggregates. (ii) $\theta_2 = 4^\circ$ (bend angle $\approx 146^\circ$) induces a twist-bend smectic ($Sm_{\rm TB}$) phase within cylindrical aggregates, while planar geometries foster an intermediate phase that has characteristics of both $Sm_{\rm SB}$ and $Sm_{\rm TB}$. (iii) $\theta_2 = 6^\circ$ (bend angle $\approx 130^\circ$) stabilizes a robust $AF\text{-}Sm$ regardless of the overall morphology of the droplet.

The remainder of the paper is organized as follows. Section~\ref{sec:model} presents the theoretical framework, including the model, simulation details, and methods used to characterize self-assembling liquid crystalline phases. Section~\ref{sec:results} reports the detailed numerical results of the analyzes in $d=2$ and $d=3$. Finally, Sec.~\ref{sec:summary} summarizes our observations.

%%%%%%%%%%%%%%%%%%%%%%%%%%%%%%%%%%
\section{Theoretical Framework}
\label{sec:model}
\subsection{Model}
\begin{figure*}%[H]
\centering
\includegraphics[width=1\linewidth]{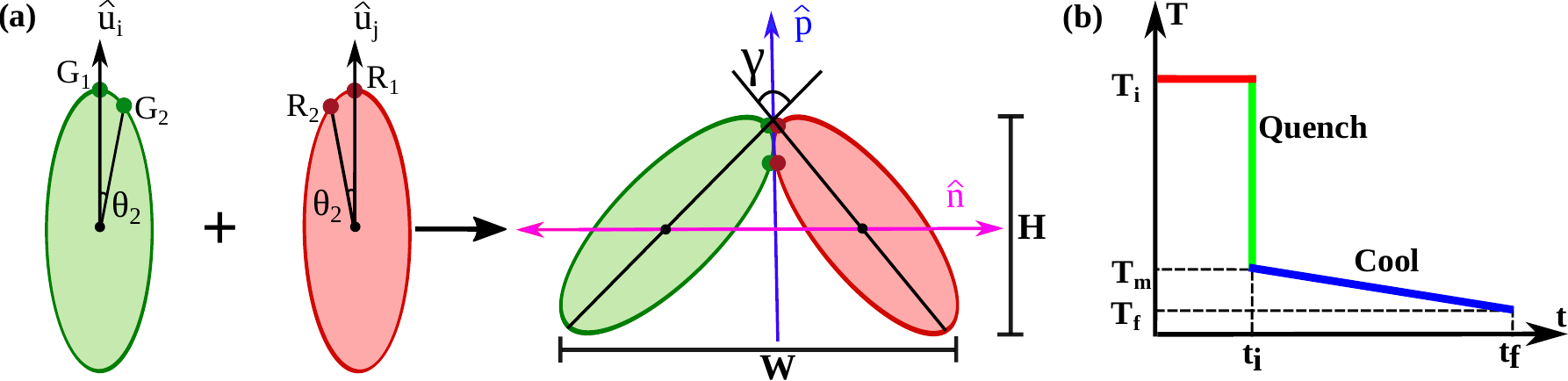}
\caption{(a) Schematic showing the conjugate pair of ellipsoidal particles (green and red) with orientations $\hat{u}_i$ and $\hat{u}_j$, each with surface patches $G_1$, $G_2$, $R_1$, and $R_2$ at angles $\theta_1$ and $\theta_2$ from the major axis. Upon self‐assembly, these monomers form an achiral dimer with nematic director $\hat{n}$ and polar order parameter $\hat{p}$. $W$ and $H$ represent the width and height of dimer. (b) Schematic of the temperature protocol: the system is quenched from a high temperature $T_i$ to an intermediate, moderately elevated temperature $T_m$, then cooled at a rate $R_c = \frac{T_m - T_f}{t_f - t_i}$ to the final temperature $T_f$.}
\label{fig:model}
\end{figure*}

We adopt the model introduced in our previous work \cite{Singh2024}, which considers a binary mixture of ellipses that interact through the GB potential and are decorated with surface patches. The system comprises two enantiomorphic (chiral) species: right-handed particles (green) with patches on their right flank and left-handed particles (red) with patches on their left flank [Fig.~\ref{fig:model}(a)]. As detailed in \cite{Singh2024}, the green particle carries two patches, $G_1$ and $G_2$ located at angles $\theta_1$ and $\theta_2$ relative to the major axis, while the red particle carries complementary patches $R_1$ and $R_2$ at identical angular positions. Specificity is enforced such that attractive interactions occur exclusively between complementary pairs ($G_1$ $R_1$  and $G_2$ $R_2$), with all other patch-patch pairs set to zero. (Note that in $d=3$, out-of-plane rotational freedom renders the left- and right-handed monomers superimposable and thus achiral; however, because the selective patch-patch pairing rules remain strictly enforced, the hierarchical dimerization and self-assembly mechanisms are unaffected.)

These surface patches are engineered to drive a hierarchical, two-stage self-assembly process. 
In the first stage, when the patch interaction energy $V_{\rm P}$ overcomes thermal fluctuations, a left-handed and a right-handed particle bind to form an achiral BC unit that is a V-shaped dimer characterized by a specific bending angle $\gamma$, a nematic director $\hat{n}$, and a polarization vector $\hat{p}$, as shown in Fig~\ref{fig:model}(a). %[\gk{perhaps we can refer to Fig. 1}] 
In the second stage, the inter-particle GB interactions drive these assembled BC dimers to organize into characteristic liquid crystalline mesophases. The model parameters $\theta_i$, $\epsilon_p$, and $\alpha$ play a crucial role in determining both the BC yield and the nature of the emergent mesophases.

The total pairwise interaction potential between particles $i$ and $j$ can therefore be expressed as: 
\begin{equation}
V_{\rm Total} = V_{\rm GB} + V_{\rm P}.
\label{eq:model}
\end{equation}
The GB potential $V_{\rm GB}$ accounts for the shape and energy anisotropy of the elliptical particles, parameterized by the standard length and energy ratios ($\kappa$, $\kappa^\prime$, $\mu$, $\nu) =$ (3, 1, 1, 3). For complete mathematical definitions, explicit functional forms, and parameter specifications of $V_{\rm GB}$, we refer the reader to \cite{Singh2024} (along with the foundational references \cite{Gay1981, Berardi1993, Bates1999, Zannoni2001}). Patch-patch interactions, denoted by $V_{\rm P}$, are modeled as a superposition of inverted Gaussian potentials~\cite{Russo2009}.
\begin{equation}
V_{\rm P}(d) = - \sum_{k \in P_i} \sum_{l \in P_j} \epsilon_{kl} \exp\left[-\frac{1}{2}\left(\frac{d_{kl}}{\alpha}\right)^2\right].
\label{eq:invGauss}
\end{equation}
%
%\label{eq:invGauss}
%\label{eq:invGauss}
Here, $\epsilon_{\rm kl}$ denotes the interaction strength between patches $k$ and $l$; $P_i$ and $P_j$ represent the sets of patches on particles $i$ and $j$ respectively. The interaction strengths $\epsilon_{G_1R_1}$ and $\epsilon_{G_2R_2}$ are set equal to $\epsilon_p$ and all other interactions are set to zero. The distance between the centers of the patches $k$ and $l$ on the surface of the ellipses is given by $d_{\rm kl}$. The parameter $\alpha$ specifies the width of the Gaussian potential, thus controlling the spatial range of patch–patch interactions. Details of the simulations that capture mesophase self-assembly from ellipsoids governed by Eqs.~(\ref{eq:model}) and (\ref{eq:invGauss}) will be presented shortly in Section~\ref{sec:results}.

%--------------------------------

%%%%%%%%%%%%%%%%%%%%%%%%%%%%%%%%%%%%%%
\subsection{Methods for phase analysis}
\label{subsec:methods}

%======================================
\subsubsection{\textbf{Bent-core characteristics}}
\label{subsec:BC}
Let the centers of mass (CM) of the left- and right-handed constituents be denoted by $\vec{r}_{\rm l, CM}$ and $\vec{r}_{\rm r, CM}$, respectively. The CM of the resulting BC unit is defined as their arithmetic mean: %[\gk{we should either use 'COM' or 'cm' for the center of mass} {\color{magenta} We now used CM}]
\begin{equation}
\label{CM}
   \vec{R}_{\rm CM} = \frac{\vec{r}_{\rm l, CM} + \vec{r}_{\rm r, CM}}{2}.
\end{equation}
Furthermore, the two orientational order parameters associated with a given dimer, namely the nematic director, $\hat{n}$ and the polar order, $\hat{p}$, can be defined in terms of the orientations $\vec{u}_{\rm l}$ and $\vec{u}_{\rm r}$ of the constituent units as: %[\gk{we should either use left/right or red/green -- for are fine with me and introduce the indices l/r, or r/g} {\color{magenta} Now, they have been made consistent.}]
\begin{equation}
\label{np}
    \hat{n}= \frac{\vec{u}_{\rm l}-\vec{u}_{\rm r}}{|\vec{u}_{\rm l}-\vec{u}_{\rm r}|}, \qquad  \hat{p} =\frac{\vec{u}_{\rm l}+\vec{u}_{\rm r}}{|\vec{u}_{\rm l}+\vec{u}_{\rm r}|}.
\end{equation}
The corresponding nematic and polar orientation angles of the dimers in the $xy$-plane, %[\gk{there is some inconsistency in denoting planes: $xy$ vs. $t - \rho$, e.g.; if you do not mind I can clear that out in the next-to-final version} {\color{magenta} We agreed to keep it as is.}]
namely $\theta_{xy}^n$ and $\theta_{xy}^p$ can be obtained from the Cartesian components of the directional unit vectors:
\begin{equation}
\label{theta_n}
\theta_{xy}^n =\frac{1}{2}
\tan^{-1}\!\left(\frac{2 n_x n_y}{n_x^2 - n_y^2}\right),
\quad
\theta_{xy}^p =
\tan^{-1}\!\left(\frac{p_y}{p_x}\right).
\end{equation}
The nematic angle of BC units spans $[0^\circ,180^\circ]$ due to the head–tail (inversion) symmetry of the nematic director ($\vec{n} = -\vec{n}$). In contrast, polar order lacks inversion symmetry, so the polar angle spans $[-180^\circ,180^\circ]$, allowing dimers with opposite orientations to be distinguished.

Similarly, the bending angle $\gamma$ of the dimers can also be defined in terms of the orientation vectors of the chiral monomers:
\begin{equation}
\label{gamma}
\gamma=\cos^{-1}\left( \frac{\vec{u}_{\rm l} \cdot \vec{u}_{\rm r}}{|\vec{u}_{\rm l}||\vec{u}_{\rm r}|}\right).
\end{equation}
As discussed in the context of Fig.~\ref{fig:model}(a), the BC unit is primarily characterized by the orientation vectors $\hat{n}$ and $\hat{p}$. In the following, we employ Eqs.~(\ref{np}), (\ref{theta_n}), and (\ref{gamma}) to quantitatively characterize the various phases that arise in the morphologies.

%=====================================
\subsubsection{\textbf{Pair correlation functions}}
\label{subsec:PCF}

In order to identify layered phases, such as the smectic phase, we resolve the pair correlation function (PCF) along axes in the local frame of reference of the BC units and average the results. The PCF resolved parallel to the local director $\hat{n}_i$ of the BCs, $g_{\parallel}(r_{\parallel})$, is defined as follows \cite{Weis1993,Caneda2014}: %\gk{$N_b$ should be defined}
\begin{equation}
g_{\parallel}(r_{\parallel})=\frac{1}{ \rho_b N_b}\left\langle\sum_{\stackrel{i,j}{i\neq j}}^{N_b}\frac{\delta(r_{\parallel} - r_{ij, \parallel})\Theta(H/2 - r_{ij,  \perp})}{H}\right\rangle,
\end{equation}
where $N_b$ is the number of BCs involved in the calculation. $r_{ij, \parallel}= |\vec{r}_{ij} \cdot \hat{n}_i|$ and $r_{ij,\perp}=|\vec{r}_{ij}\times\hat{n}_i|$ are the parallel and perpendicular components of the separation $r_{ij}$ with respect to $\hat{n}_i$, respectively. Furthermore, $H$ and $W$ are the average height and width of the BCs, as shown in Fig.~\ref{fig:model}(a)%[\gk{refer to Fig. 1}] 
(\textit{i.e.}, the average extension of the BCs in the direction perpendicular to $\hat{n}_i$), and $\Theta (x)$ is the Heaviside step function, which ensures that only BCs within the same layer as the reference BC (with index $i$) are included in the computation. Similarly, $g_{\perp}(r_{\perp})$, which resolves PCF in the direction perpendicular to the local director, is defined as~\cite{Weis1993, Caneda2014}
\begin{equation}
g_{\perp}(r_{\perp})=\frac{1}{\rho_{\rm b} N_{\rm b}}\left\langle\sum_{\stackrel{i,j}{i\neq j}}^{N_{\rm b}}\frac{\delta(r_{\perp} - r_{ij, \perp})\Theta(W/2 - r_{ij,  \parallel})}{W}\right\rangle.
\end{equation}
%
%where $W$ is the average width of the BCs {\color{magenta} as shown in Fig.~\ref{fig:model}(a).} 
%[\gk{refer to Fig. 1}. {\color{magenta}Done.}]

%====================================
\subsubsection{\textbf{2d structure factor in director space}}
\label{subsec:2d-SF}

%[\gk{as discussed in our previous meeting: here allusions are made to the MD simulations which then follow in Sec. III; I am fine with the simulations presented there, however as we talk here about domains and $L_x$ and $L_z$ it might be useful to note that details of the simulations will be presented later.}{\color{magenta} We now added this information at the end of Section IIA.}]

To quantify the spatial organization of particles within an orientationally ordered domain, we compute the static structure factor in a directed coordinate system defined by the nematic director of the domain and the orthogonal polar order. For each domain, the local nematic director is obtained as the normalized eigenvector associated with the largest eigenvalue of the $d=2$ nematic order tensor; the perpendicular unit vector then defines the transverse direction. Defining the director by $\hat{n}=(n_x, n_y)$, the orthogonal unit vector is $\hat{n}_{\perp}=(-n_y, n_x)$. For a particle at position $\vec{r}_j=(x_j, y_j)$, its coordinates in the director-based frame follow from the projection onto these basis vectors:
\begin{equation}
\begin{aligned}
r_{j,\parallel} &= \vec{r}_j\cdot\hat{n}
= x_j n_x + y_j n_y, \\
r_{j,\perp} &= \vec{r}_j\cdot\hat{n}_{\perp}
= -x_j n_y + y_j n_x.
\end{aligned}
\end{equation}
The reciprocal-space vector is expressed in the same local basis, $\vec{q}=
q_{\parallel}\hat{n} + q_{\perp}\hat{n}_{\perp}$, and the director-resolved structure factor is evaluated as \cite{HansenMcDonald2013}
\begin{equation}
S(q_{\parallel},q_{\perp})
=
\frac{1}{N_d}
\left|
\sum_{j=1}^{N_d}
\exp\left[
i\left(
q_{\parallel}r_{j,\parallel}+
q_{\perp}r_{j,\perp}
\right)
\right]
\right|^2,
\end{equation}
where $N_{\rm d}$ denotes the number of particles that belong to the selected orientational domain. In this formulation, $q_{\parallel}$ selectively probes density fluctuations parallel to the local nematic director, while $q_{\perp}$ probes fluctuations perpendicular to it. This local representation enables the characterization of anisotropic spatial correlations with respect to the intrinsic orientation of each domain, thus avoiding reliance on a fixed laboratory-framework $(q_x,q_y)$ decomposition.  In our simulations, $q_{\parallel}$ and $q_{\perp}$ are sampled on discrete reciprocal-space grids:
\begin{equation}
q_{\parallel}=\frac{2\pi m}{L_x},
\qquad
q_{\perp}=\frac{2\pi n}{L_y},
\end{equation}
where $L_x$ and $L_y$ are the dimensions of the simulation box along the $x$ and $y$ axes, with integer indices $m,n\in[-n_{q,\max},n_{q,\max}]$ and $n_{q,\max}=10$. The zero-wave vector mode $(q_{\parallel},q_{\perp})=(0,0)$, which yields the trivial contribution $S(0,0)=N_d$, is omitted from visualization. %{\color{magenta} (The details of the simulations will be presented shortly.)}

%====================================
\subsubsection{\textbf{Calculation of splay, bend and twist fields}}
\label{subsec:SBT}
These continuum fields quantify spatial modulations of the nematic director arising from the intrinsic curvature of the constituent molecules. To evaluate them for individual particles, we employ a discrete finite-difference scheme to calculate the divergence and curl of the local director field $\hat{n}_i$. For particle $i$, these quantities are defined as: 
\begin{equation}
(\nabla\cdot\vec{n})_i
\approx
\frac{1}{N_i}
\sum_{j\in\mathcal{N}i}
\frac{\vec{r}_{ij}\cdot\Delta\vec{n}_{ij}
}{r_{ij}^{2}},
\end{equation}
\begin{equation}
(\nabla\times\vec{n})_i
\approx
\frac{1}{N_i}
\sum_{j\in\mathcal{N}i}
\frac{\vec{r}_{ij}\times\Delta\vec{n}_{ij}}{r_{ij}^{2}},
\end{equation}
where $\Delta\vec{n}_{ij}=\vec{n}_i-\vec{n}_j$ and $\vec{r}_{ij}=\vec{r}_i-\vec{r}_j$ denote the pairwise differences in the local director and position vectors, and $N_i$ denotes the nearest-neighbors (NNs) of particle $i$. In this procedure, NNs %[\gk{I am not so sure to what 'they' refer to} {\color{magenta} Now, we have used NN by defining it earlier.}] 
are determined by integrating the PCF up to its first minimum. Using these divergence and curl operators, the modulated fields associated with particle $i$ can be computed as: 
\begin{eqnarray}
S_i&=& \left|\vec{n}_i(\nabla\cdot\vec{n})_i\right|,\\
 B_i &=&\left|\vec{n}_i \times (\nabla \times \vec{n})_i\right|, \\
 T_i &=& -\vec{n}_i \cdot (\nabla \times \vec{n})_i.
\end{eqnarray}

%====================================
\subsubsection{\textbf{Identification of splay-bend and twist-bend phases}}
\label{subsec:LC-SB}

To investigate the emergence of director modulated structures in nematic or smectic phases, we evaluate the longitudinal orientational correlation functions associated with $\hat{n}$, $\hat{p}$, and the local chirality $h$. %[\gk{the symbol $h$ is used twice for different quantities -- see Fig. 1} {\color{magenta} Now, we are using H for BC height and h for chirality.}] 
These quantities are defined as follows \cite{Greco2015, Stone1978}:
\begin{equation}
C^{n}_{\parallel}(r_\parallel)=\sum_{i \neq j} \frac{\delta(r_{ij, \parallel}-r_\parallel)}{\sum_{i \neq j} \delta(r_{ij, \parallel}-r_\parallel)} P_2(\hat{n}_i \cdot \hat{n}_j),    
\end{equation}
\begin{equation}
C^{p}_{\parallel}(r_\parallel)=\sum_{i \neq j} 
\frac{\delta(r_{ij, \parallel}-r_\parallel)}{\sum_{i \neq j} \delta(r_{ij, \parallel}-r_\parallel)} \hat{p}_i \cdot \hat{p}_j, 
\end{equation}
\begin{equation}
C^{h}_{\parallel}(r_\parallel)=
\sum_{i \neq j} \frac{\delta(r_{ij, \parallel}-r_\parallel)}{\sum_{i \neq j} \delta(r_{ij, \parallel}-r_\parallel)}\left[
(\hat{n}_i \times \hat{n}_j)
\cdot
\hat{r}_{ij, \parallel}
\right](\hat{n}_i \cdot \hat{n}_j).
\end{equation}
%
%[\gk{the notation $r_{ij \parallel}$ vs. $r_{ij, \parallel}$ is not fully consistent} {\color{magenta} Now we make notation consistent i.e., $r_{ij, \parallel}$}]
Here, $r_{ij_{\parallel}}$ is the separation between BC dimers $i$ and $j$ along the average nematic director of the given orientationally ordered domain, and $P_2(x) = (3x^2-1)/2$ is the Legendre polynomial of degree two. These correlations have been computed using the local particle director for configurations at $\theta_2 = 2^\circ$ and $6^\circ$, due to the presence of multiple aggregates. In contrast, for $\theta_2 = 4^\circ$, where director modulation is observed, we used the global director of the largest aggregate, which contains nearly 80\% dimers.

Evaluation of $C^{n}_{\parallel}(r_\parallel)$ provides a quantitative measure of nematic-like orientational order in the system.  In a uniform nematic phase, this correlation function remains constant, reflecting the mutual alignment of particles along a common director. In contrast, in the $N_{\rm TB}$ phase, the local alignment direction rotates conically around the helical axis. This spatially periodic rotation of the director causes oscillations in the order parameter. The quantity $C^{p}_{\parallel}(r_\parallel)$ denotes the polar orientational correlations between particles along the average nematic director. This order parameter is zero in the nematic phase and takes values in the range \([-1,1]\) for polar phases, corresponding to antiparallel and parallel particle alignments, respectively. %The quantity $C^{p}_{\parallel}(r_\parallel)$ denotes the polar orientational correlation function between polar vectors lying on distinct planes perpendicular to the nematic director. This order parameter is zero in the nematic phase and ranges from \([-1,1]\) in the polar phase, corresponding to antiparallel and parallel particle alignment, respectively.
In the $N_{\rm TB}$ phase, the longitudinal polar correlation exhibits sinusoidal oscillations, with the polar order spiraling along the helical axis. Evaluation of $C^{h}_{\parallel}(r_\parallel)$ confirms the helical order in the system, allowing the determination of the pitch of the $N_{\rm TB}$ phase. This correlation function is highly sensitive to the chirality of pair correlations associated with the nematic order of the particles.

%--------------------------------
\begin{figure*}%[H]
\centering
\includegraphics[width=0.95\linewidth]{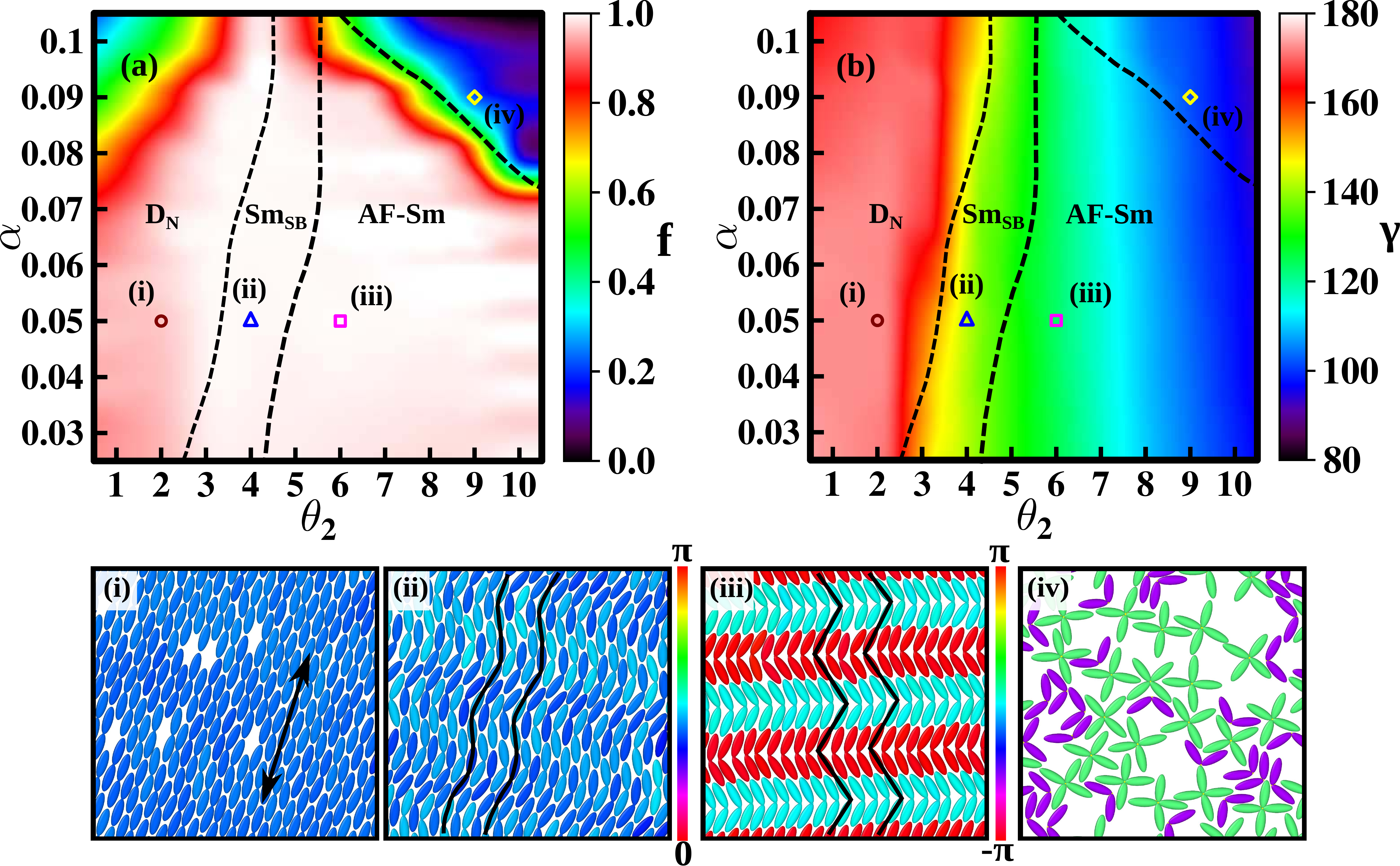}
\caption{(a,b) State diagram in $d=2$ for the BC dimer system in the $\alpha$–$\theta_2$ plane %[\gk{see comment above about the consistency to denote planes} {\color{magenta} We agreed to keep it unchanged.}] 
for $\epsilon_p = 15$, $\rho = 0.4$, and $T = 1.2$. The background colors represent the BC yield $f$ in (a) and the bend angle $\gamma$ in (b). The dashed lines indicate approximate boundaries between the observed states: (i) disclinated nematic $D_{\rm N}$, (ii) splay-bend smectic $Sm_{\rm SB}$, (iii) antiferroelectric smectic $AF$\text{-}$Sm$, and (iv) aster-dimer fluid. Panels (i)-(iv) show only a zoomed-in portion of the simulation box. The dimers are color coded by the director angle $\theta_{xy}^n$ in panels (i) and (ii), and by the polar angle $\theta_{xy}^p$ in panel (iii), both angles as defined in Eq.~(\ref{theta_n}). %[\gk{perhaps refer to the equation in the text}]. 
The black arrows and wavy lines are visual guides indicating (i) orientational ordering, (ii) splay-bend director modulations, and (iii) anti-ferroelectric order. In panel (iv), purple and green denote dimers and asters, respectively.}
\label{fig:phase_diagram}
\end{figure*}

%=================================
\section{Detailed numerical results}
\label{sec:results}
We used extensive MD simulations to obtain the hierarchical self-assembly of patchy ellipsoids in mesophases in $d=2$ and $d=3$. The self-assembly is initiated  by considering an equimolar mixture of right-handed (green) and left-handed (red) ellipsoidal particles, each functionalized with a pair of surface patches optimized to achieve a BC yield close to unity. As detailed in Sec.~\ref{sec:model}, the ellipsoidal monomers interact via the GB potential, which is governed by four fundamental parameters: ($\kappa$, $\kappa^\prime$, $\mu$, $\nu) =$ (3, 1, 1, 3). %[\gk{we might put these values -- here and below -- also to the passage where we introduce the model} {\color{magenta} We have also added this information to the model section.}] 
These values are chosen based on the experimental relevance, as discussed in detail in~\cite{Singh2024}. The strength of the patch-patch interaction is set to $\epsilon_p = 15$ (in reduced units), ensuring persistent stability of the dimer throughout the investigated temperature regime~\cite{Singh2024}.

All MD simulations have been conducted in the canonical ensemble (NVT) using LAMMPS software~\cite{LAMMPS, Plimpton1995}, with the temperature maintained by the Nos\'e-Hoover thermostat \cite{Frenkel2023, Hoover1985, Hoover1999}. Periodic boundary conditions with the minimum image convention are applied in all directions. Calculations are performed in reduced Lennard-Jones units: $T^*= k_{\rm B}T/\epsilon_0$, $ \Delta t^*= \Delta t/ \sqrt{m \sigma_0^2/ \epsilon_0}$, where $k_{\rm B}$ is the Boltzmann constant. (The asterisks are omitted in subsequent discussions.) The equations of motion are integrated using the velocity-Verlet algorithm with a simulation time step of $\Delta t = 0.001$ \cite{Andersen1983}.

The system containing $N=4000$ patchy ellipsoids is initialized on a regular lattice in a square box on the side $L$, depending on the desired density $\rho=(\pi \sigma_{\parallel} \sigma_{\perp})N/L^2$, where $ \sigma_{\parallel}$  and $ \sigma_{\perp}$ are the major and minor axes of the ellipsoids, respectively, with $\sigma_{\parallel} / \sigma_{\perp} = 3$. %
%[\gk{should we specify this ratio?}] 
The initial lattice configuration is first equilibrated in a homogeneous state at $T=3$ for the $10^5$ MD steps, after which it is quenched to the desired target temperature and allowed to equilibrate. To minimize temperature-dependent variations in BC dimer yield, we adopt the annealing protocol illustrated in Fig.~\ref{fig:model}(b). A homogeneous reference state is first established at an initial high temperature $T_i$ up to time $t_i$. The system is then quenched to an intermediate temperature $T_m$, chosen slightly above the final target temperature $T_f$. This is followed by a controlled cooling ramp from $T_m\rightarrow T_f$ over the interval $t_f - t_i$. For $d=2$ simulations, we set $T_m=1.5$ and $T_f=1.2$, with $t_f=10^5$. For $d=3$ simulations, we set $T_m=1.95$ and $T_f=1.8$ for $\theta_2 = 2^\circ$. For $\theta_2 = 4^\circ$ and $6^\circ$, we instead set $T_m=1.8$ and $T_f=1.65$ and $t_f = 4 \times 10^4$. All reported quantities represent ensemble averages over 10 independent runs.

%----------------------------------
\begin{figure*}%[H]
\centering
\includegraphics[width=0.95\linewidth]{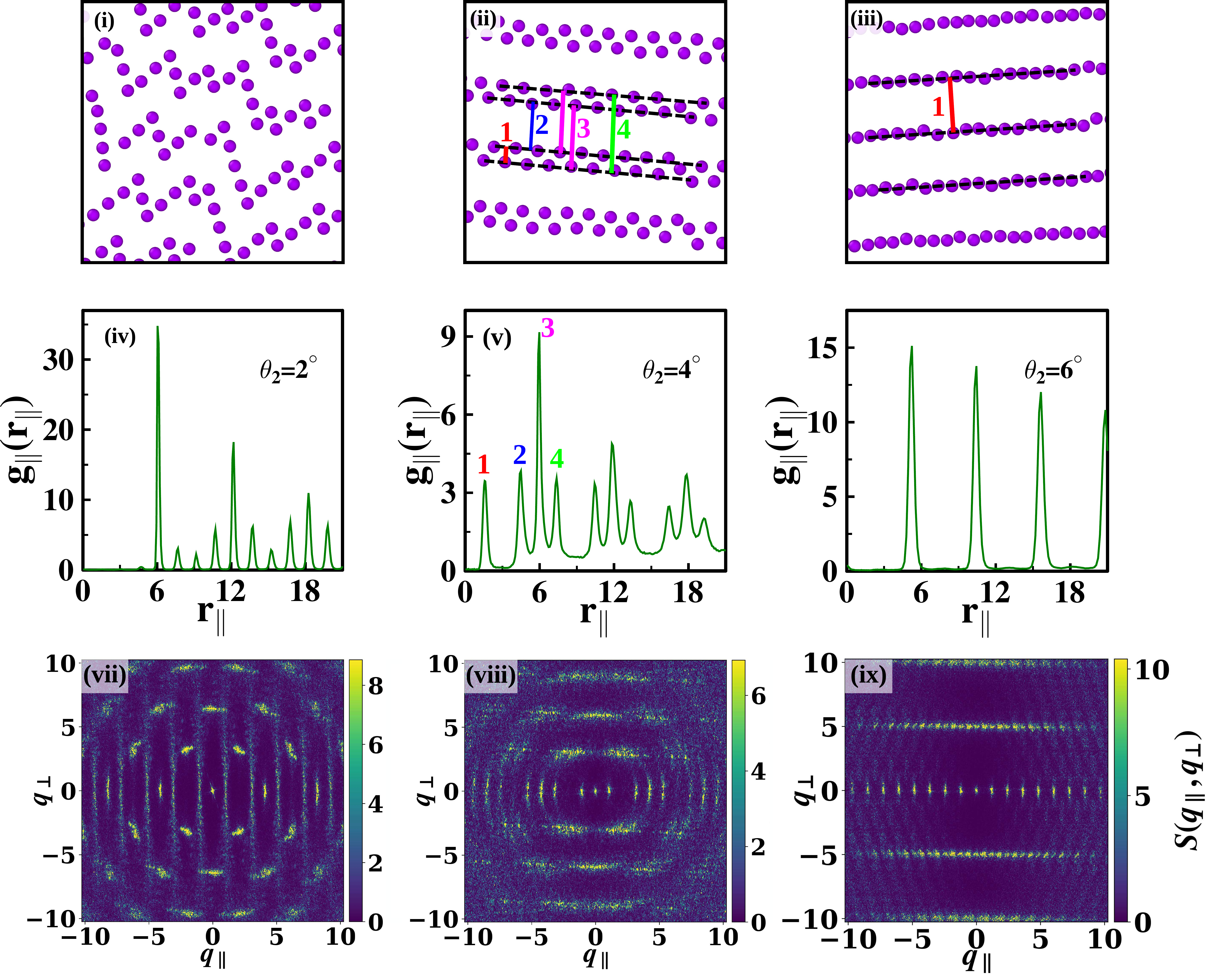}
\caption{CM configurations of the BC dimers in (i) the $D_{\rm N}$ phase at $\theta_2 = 2^\circ$, (ii) the $Sm_{\rm SB}$ phase at $\theta_2 = 4^\circ$, and (iii) the $AF$\text{-}$Sm$ phase at $\theta_2 = 6^\circ$. The corresponding longitudinal PCFs, $g_{\parallel}(r_{\parallel})$ vs $r_{\parallel}$, for (iv) $\theta_2 = 2^\circ$, (v) $\theta_2 = 4^\circ$, and (vi) $\theta_2 = 6^\circ$. The corresponding 2d structure-factors in reciprocal space $S(q_{\parallel}, q_{\perp})$ shown as heat-maps for (vii) $\theta_2 = 2^\circ$, (viii) $\theta_2 = 4^\circ$, and (ix) $\theta_2 = 6^\circ$. The colored lines and numbering in panels (ii) and (iii) denote the layer spacings contributing to the $g_{\parallel}(r_{\parallel})$ peaks marked in panels (v) and (vi), respectively. %[\gk{in a previous version of the manuscript 'associated scanning cylinder widths were reported; is this obsolete now?; furhter red and magenta -- panel (ii) -- might be difficult to distinguish} \color{magenta} we agreed to keep it as is]
}
% The associated scanning cylinder widths are 1.2, 1.9, and 2.3, respectively.
\label{fig:2d_pcf}
\end{figure*}

To control the geometry of the dimer, the position of the first patch is fixed at the pole ($\theta_1=0^\circ$), and the location of the second patch is systematically varied. This angular variation modulates the angle of bending of the dimer $\gamma$, thereby altering the effective lateral width $W = 6\sin(\gamma/2)$ and the height of the dimer $H = 1 + 3\cos(\gamma/2)$. We study the parameter space $\alpha$\textbf{-}$\theta_2$ at a fixed patch–patch interaction strength in $d=2$, 3 and observe a range of liquid-crystalline phases. Subsequently, we focus on the placement of patches $\theta_2=2^\circ$, $4^\circ$, and $6^\circ$ corresponding to $\gamma = 173.0^\circ$, $146.3^\circ$, and $129.7^\circ$, yielding effective dimensions $(W, H) = (5.99, 1.18)$, $(5.74, 1.87)$, and $(5.43, 2.28)$, respectively. %[\gk{here the double use of $h$ might be puzzling} {\color{magenta} Now, we are using H for height and h for chirality.}] 
Selecting these specific geometries allows us to systematically trace how increasing structural kink -- transitioning from weakly bent, rod-like dimers to strongly BC units -- drives the emergence of exotic chiral and polar mesophases.

%%%%%%%%%%%%%%%%%%%%%%%%%%%%%%%%%%
\subsection{Bent-Core Liquid-Crystal Phases in $d=2$}

As a first step, in Fig.~\ref{fig:phase_diagram}, we present the $d=2$ state diagram at $\rho=0.4$ and $T=1.2$, mapped across the interaction range $\alpha$ and patch placement $\theta_2$. The background color-map in Fig.~\ref{fig:phase_diagram}(a) encodes the BC yield $f$ stabilized by the annealing protocol [see Appendix Fig.~\ref{fig:yield}(a) that provides corresponding data for prototypical state points (i)-(iii)]. The background color-map in Fig.~\ref{fig:phase_diagram}(b) encodes the ensemble-averaged dimer bend angle {\color{magenta}$\langle \gamma \rangle$}. %[\gk{perhaps we can use here $\langle \gamma \rangle$ to distinguish the averaged angle from the actual value} {\color{magenta} We have now replaced $\gamma$ to $\langle \gamma \rangle$}.] 
[Appendix Fig.~\ref{fig:yield}(b) presents the mean and variance of $P(\gamma)$ for data points (i) - (iii).] In general, while large $\alpha$ promotes multi-monomer asters [region (iv)] \cite{Singh2024}, $\theta_2$ systematically tunes $\gamma$ across the experimentally relevant regime for bent molecules \cite{Weissflog2005, Gortz2010, Bergquist2017}.

The state boundaries (dotted lines) in Figs.~\ref{fig:phase_diagram}(a,b) demarcate four distinct regimes illustrated in the snapshots (i)–(iv):
(i) Disclinated Nematic ($D_{\rm N}$): 
Temperature-induced misalignments and defects disrupt long-range positional correlations while maintaining orientational order, resulting in a structure factor reminiscent of the hexatic phase \cite{Keim2007, Zaluzhnyy2022}. %[\gk{should be more specific about hexatic?} {\color{magenta} We have now added two reference [64, 65] corresponding to hexatic order and slightly changed the text.}]
(ii) $Sm_{\rm SB}$: Zig-zag smectic layers with spatial modulation of the nematic director along the layer normal.
(iii) $AF\text{-}Sm$: Monolayers of BC dimers with alternating antiparallel polar vectors perpendicular to the layer normal.
(iv) Aster–Dimer Fluid: Coexisting dimer and multi-particle aster aggregates. %[\gk{the latter ones consisting of three or four particles}]
%Note that the morphology in Fig.~\ref{fig:phase_diagram}(i) is not a pure nematic phase, but laden with defects because of misaligned nearly linear dimers that can remain trapped at indicated temperature. The phase is therefore characterized by strong local alignments but suppressed global order.
Panels (i)-(iv) only show a zoomed-in portion of the simulation box; the complete configurations are presented in Appendix Fig.~\ref{fig:full_mor}, consisting of multiple orientationally ordered domains. We will study the characteristics of these phases in detail in the following.

Figs.~\ref{fig:2d_pcf}(i)-(iii) show the CM positions of the BC dimers for the configurations shown in Figs.~\ref{fig:phase_diagram}(i)-(iii), corresponding to the $D_{\rm N}$, $Sm_{\rm SB}$ and $AF$-$Sm$ states. Although near $180^\circ$-bend angle ellipsoids tend to maximize entropy via interstice packing, yielding a layered, disordered zig-zag motif without global periodicity, the slight bending introduces additional geometric frustration that disrupts space-tiling [Fig. 3(i)]. This positional ordering manifests itself in the parallel CM PCF $g_{\parallel}(r_{\parallel})$ as slowly decaying, regularly spaced peaks [Fig. 3(iv)]. The corresponding $2d$ structure factor $S(\mathbf{q})$ in the local director space [Fig. 3(vii)] exhibits sixfold symmetric scattering spots that broaden at large $q$, alongside fainter diffuse lines at odd $q_{\parallel}$ intervals. Rather than signaling a true hexatic phase, this sixfold signature originates from localized, incomplete hexagonal packing motifs embedded within the random zig-zag dimer arrangement.

The $Sm_{\rm SB}$ phase is characterized by layered structures with a more regular zig-zag arrangement, resulting from the alternating staggering of nearest-neighbor dimers within each layer. As indicated by the red line in Fig.~\ref{fig:2d_pcf}(ii), the first peak in $g_{\parallel}(r_{\parallel})$ [Fig.~\ref{fig:2d_pcf}(v)] corresponds to the width of this zig-zag motif. Subsequent peaks appear in groups of three, reflecting three distinct inter-layer CM separations highlighted by the blue, magenta, and green lines in Fig.~\ref{fig:2d_pcf}(ii). These correlations decay faster than those in the $D_{\rm N}$ phase, forming smooth oscillations beyond the first two layers. The corresponding structure factor exhibits scattering features along $q_{\parallel}$ that are slightly stretched orthogonally -- matching the characteristic length scales in $g_{\parallel}(r_{\parallel})$ -- along with diffuse scattering in other directions, while retaining weak hexatic-like signatures from partial hexagonal motifs.

Finally, the $AF\text{-}Sm$ phase is characterized by dimer CM monolayers featuring antiparallel polar ordering between alternate layers [Fig.~\ref{fig:2d_pcf}(iii)]. This layered periodicity manifests itself as sharp, regularly spaced peaks in $g_{\parallel}(r_{\parallel})$ [Fig.~\ref{fig:2d_pcf}(vi)]. In director space, the corresponding structure factor displays sharp spots along $q_{\parallel}$ coupled with diffuse scattering in the orthogonal direction [Fig.~\ref{fig:2d_pcf}(ix)]. Across all three phases ($D_{\rm N}$, $Sm_{\rm SB}$, and $AF\text{-}Sm$), the persistence of diffuse structure factor features perpendicular to the nematic director indicates underlying liquid-like behavior along that direction.

%----------------------------------
\begin{figure}%[H]
\centering
\includegraphics[width=0.98\linewidth]{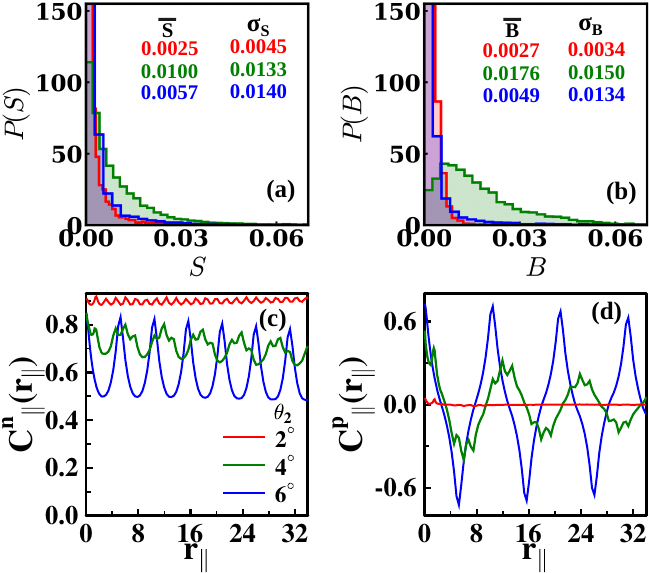}
\caption{Histogram of (a) splay and (b) bend distortion fields in $d=2$ for $\theta_2 = 2^\circ$ (red), $4^\circ$ (green), and $6^\circ$ (blue). The mean and standard deviation of the distributions are indicated within each plot. The corresponding orientational correlation functions computed for (c) the nematic order, $C^n_{\parallel}(r_{\parallel})$ vs. $r_{\parallel}$, and (d) the polar order, $C^p_{\parallel}(r_{\parallel})$ vs. $r_{\parallel}$, as defined in Sec.~\ref{subsec:LC-SB}.}
\label{2d_SB}
\end{figure}

To further characterize the observed phases, we examined the spatial modulation of the nematic director field across each state. Specifically, we compute the splay and bend order parameters associated with individual particles using the numerical procedures detailed in Sec.~\ref{subsec:SBT}. The splay order measures the local divergence or convergence of the director field, whereas the bend order quantifies the local curvature of its streamlines.

%[\gk{I guess these are probability distributions; are they normalized? - the reader/referee might ask} {\color{magenta} They are histograms, and now we changed the word from probability to ``histogram''.}] 
The histograms of splay and bend orders for the phases at $\theta_2 = 2^\circ$, $4^\circ$, and $6^\circ$ are shown in Figs.~\ref{2d_SB}(a) and (b), respectively. The $Sm_{\rm SB}$ phase at $\theta_2 = 4^\circ$ exhibits pronounced splay and bend signatures arising from continuous smooth distortions of the director field -- a consequence of the geometric requirement in $d=2$ where extended BC assemblies couple bend deformations with accompanying splay distortions. By contrast, the $D_{\rm N}$ phase features a nearly uniform director field with negligible local distortions. Similarly, although the $AF\text{-}Sm$ phase is characterized by alternating anti-ferroelectric ordering of the polar vectors in adjacent layers, the underlying nematic directors of the dimers remain largely parallel to each other, yielding splay and bend distributions that closely resemble those of the $D_{\rm N}$ phase.

%----------------------------------
\begin{figure*}%[H]
\centering
\includegraphics[width=1\linewidth]{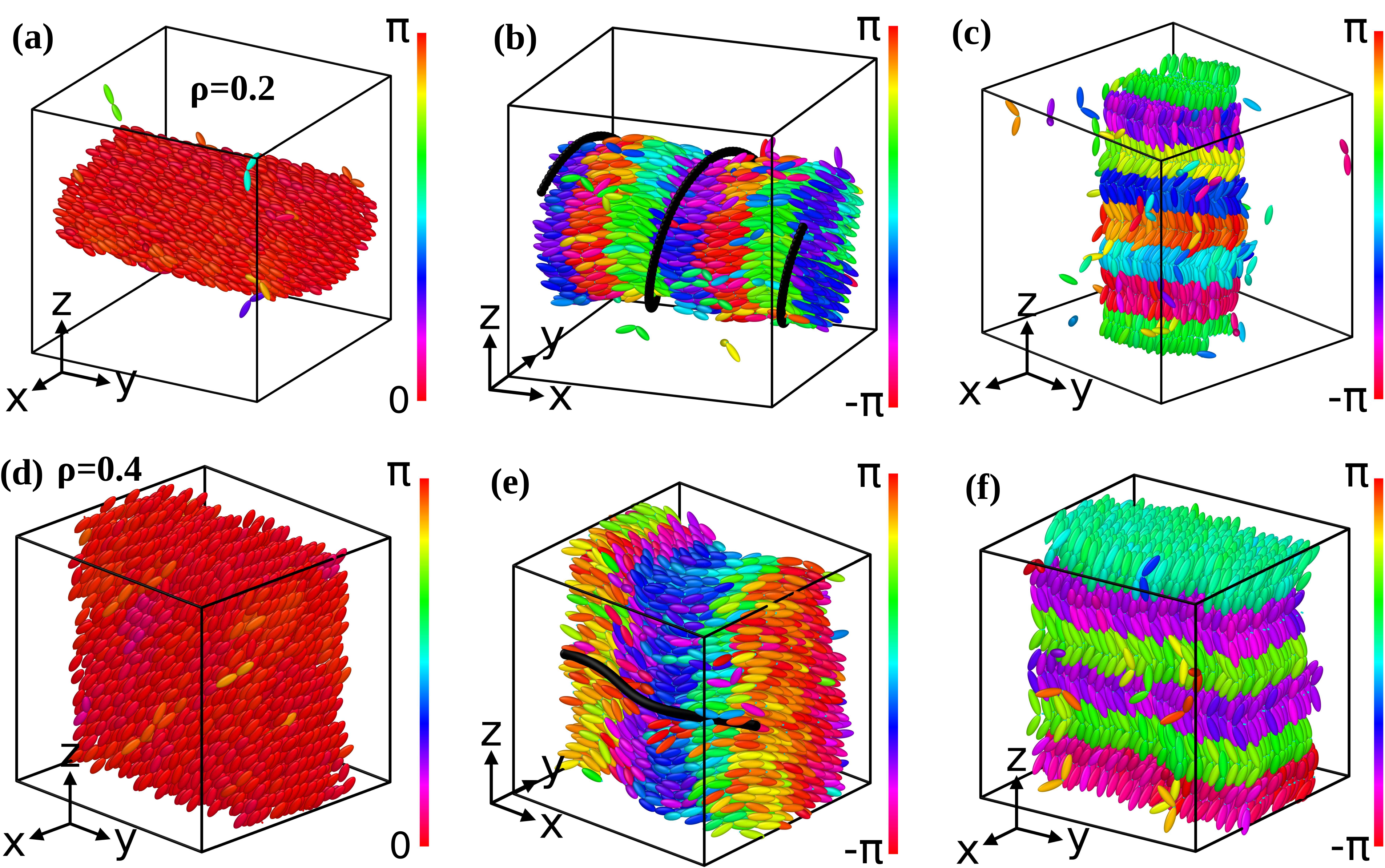}
\caption{(a)--(f) Snapshots of the mesoscopic BCLC phases in $d=3$. The top row shows configurations obtained at density $\rho=0.2$, with cylindrical droplet morphologies: (a) $D_N$ phase at $\theta_2=2^\circ$ (color-mapped by $\theta_{yz}^n$); (b) $Sm_{\rm TB}$ phase at $\theta_2=4^\circ$ (color-mapped by $\theta_{yz}^p$); (c) $AF$\textbf{-}$Sm$ phase at $\theta_2=6^\circ$ (color-mapped by $\theta_{xy}^p$). The bottom row shows configurations obtained at $\rho = 0.4$, with planar droplet morphologies: (d) $D_{\rm N}$ at $\theta_2=2^\circ$ (color-mapped by $\theta_{xz}^n$); (e) an intermediate state between $Sm_{\rm SB}$ and $Sm_{\rm TB}$ ordering at $\theta_2 = 4^\circ$ (color-mapped by $\theta_{yz}^p$); (f) $AF$\textbf{-}$Sm$ phase at $\theta_2=6^\circ$ (color-mapped by $\theta_{xp}^p$). The black lines are visual guides indicating the twisting of polar order in (b) and director modulations in (e). %[\gk{would it be possible to change the ranges of the color bars to $\pm \pi$} %\color{magenta} We have now changed the color bar range.]}
}
% In panels (a) and (d), $T_m = 1.95$ and $T_f = 1.8$; in the other panels $T_m = 1.8$ and $T_f = 1.65$.
\label{fig:3D_mor}
\end{figure*}

An additional diagnostic for phase characterization is provided by the longitudinal orientational correlation functions for nematic and polar order, evaluated as outlined in Sec.~\ref{subsec:LC-SB}.  The longitudinal nematic correlation function, $C_{\parallel}^n(r_{\parallel})$, is shown in Fig.~\ref{2d_SB}(c). In the $D_{\rm N}$ phase, $C_{\parallel}^n(r_{\parallel})$ remains high ($\sim 0.9$), %with minimal decay 
%[\gk{I donot see this decay. \color{magenta} Now we have removed "with minimal decay"}], 
reflecting a uniform nematic director field free of significant modulations. Although the $AF\text{-}Sm$ phase also possesses a nearly uniform director field, $C_{\parallel}^n(r_{\parallel})$ displays pronounced long-range oscillations; these arise primarily from smectic density modulations across adjacent layers rather than director distortions. In contrast, the $Sm_{\rm SB}$ phase exhibits weaker oscillations driven by the combined effects of zig-zag layer density variations and periodic splay-bend director field modulations.

Fig.~\ref{2d_SB}(d) displays the longitudinal polar correlation function $C_{\parallel}^p(r_{\parallel})$, which probes the relative alignment (parallel versus antiparallel) of dimer polar vectors along the director normal. In the $D_{\rm N}$ phase, $C_{\parallel}^p(r_{\parallel}) \approx 0$ over all distances, confirming the macroscopic nonpolar character and uncorrelated dipole orientations of neighboring dimers. Both the $Sm_{\rm SB}$ and $AF\text{-}Sm$ phases exhibit oscillating polar correlations that reflect periodic inversions of polarity along $r_{\parallel}$. Although the $AF\text{-}Sm$ phase shows strong, persistent antiparallel oscillations characteristic of long-range antiferroelectric layer ordering, the oscillations in the $Sm_{\rm SB}$ phase decay rapidly indicating a lack of long-range polar correlations (see Fig.~\ref{fig:full_mor}(b)). 
%[\gk{is there some explanation for the rapid decay?}]

%%%%%%%%%%%%%%%%%%%%%%%%%%%%%%%%%%
\subsection{Bent-Core Liquid-Crystal Phases in $d=3$}

We now turn our attention to the self-assembled mesoscopic phases in $d=3$. Due to computational constraints, rather than mapping the full $\theta_2$\text{–}$\alpha$ state diagram as in $d=2$, we focus on prototypical slices with the second patch fixed at $\theta_2 = 2^\circ$, $4^\circ$, and $6^\circ$. Representative $d=3$ morphologies at these patch locations are shown in Fig.~\ref{fig:3D_mor} for densities $\rho = 0.2$ (top row) and $\rho = 0.4$ (bottom row). In particular, the resulting equilibrated architectures exhibit a strong density-driven structural hierarchy, organized into cylindrical aggregates at $\rho = 0.2$ and planar slabs at $\rho = 0.4$. The emergence of these minimum-energy geometries aligns with behavior observed in our prior studies of both non-magnetic Lennard-Jones and dipolar Stockmayer fluids \cite{Singh2023accelerated,Singh2023phase, Singh2025}.

%----------------------------------
\begin{figure}%[H]
\centering
\includegraphics[width=0.98\linewidth]{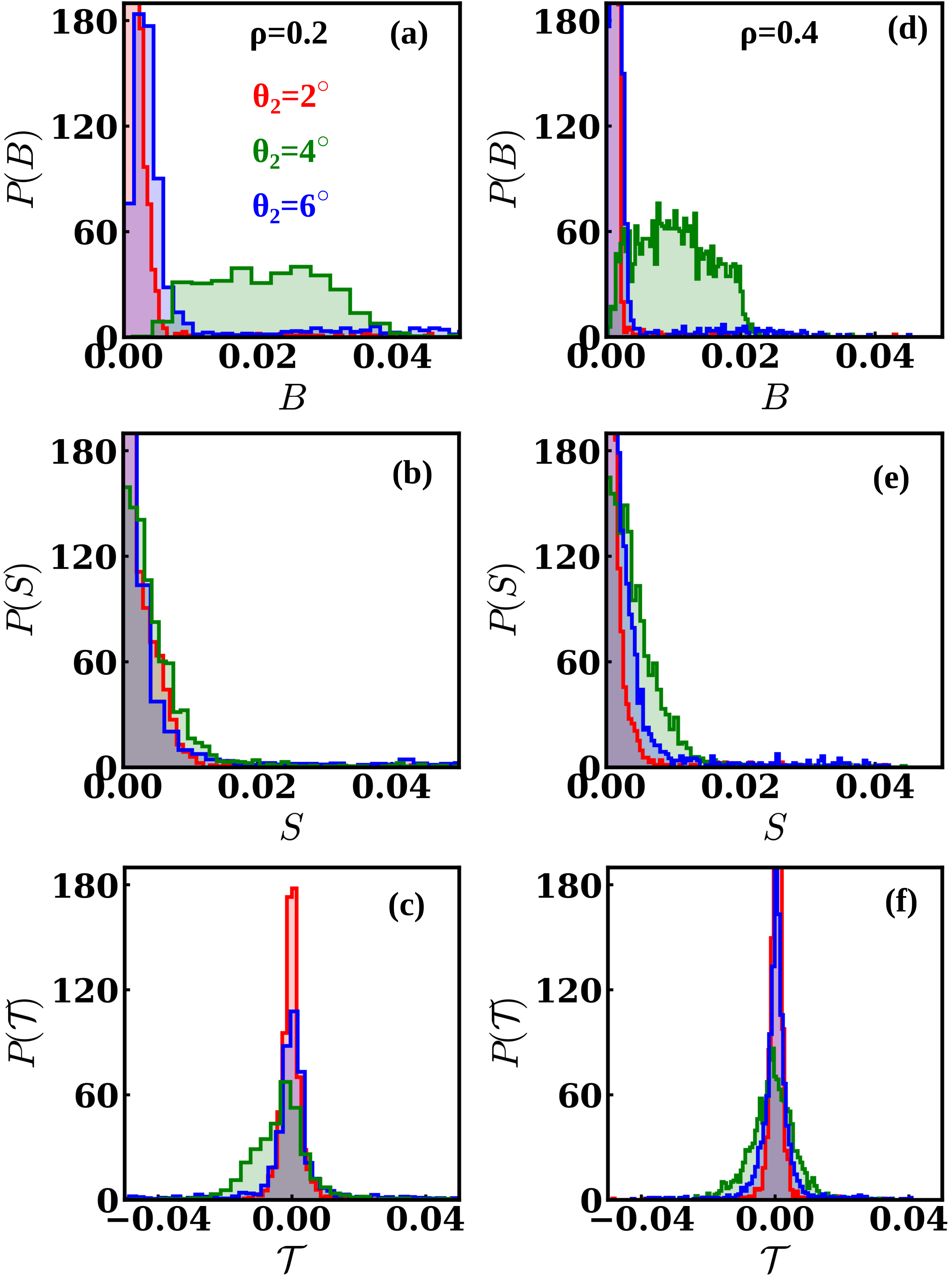}
\caption{Histograms of bend, splay, and twist fields for the configurations shown in Fig.~\ref{fig:3D_mor}, for $\theta_2 = 2^{\circ}$ (red), $4^{\circ}$ (green) and $6^{\circ}$ (blue). The left column corresponds to  cylindrical morphologies at density $\rho=0.2$  and the right column corresponds to planar morphologies at $\rho=0.4$.}
\label{fig:SBT}
\end{figure}

The morphologies in Fig.~\ref{fig:3D_mor}(a) and (d), corresponding to $\theta_2=2^\circ$, are color coded by the nematic angle $\theta^n$, calculated from the projection of $\hat{n}_i$ on the $yz$-plane in (a) and the $xz$-plane in (d). They reveal a pronounced orientational order similar to the $D_{\rm N}$ phase in $d=2$. Furthermore, as demonstrated in Fig.~\ref{fig:pcf_2} of the Appendix, self-assemblies are accompanied by longitudinal positional correlations along the local nematic director. The morphologies in Fig.~\ref{fig:3D_mor}(b) and (e) at $\theta_2=4^\circ$ are color coded using the polar order parameter $\theta^p$.  There are indications of twist and splay  (black lines) arrangements, which will be analyzed in detail shortly. Similarly, the morphologies in Fig.~\ref{fig:3D_mor}(c) and (f), also colored by $\theta^p$, show a distinct layered organization of self-assembled BCs. The CM configurations and the PCFs shown in Fig.~\ref{fig:pcf_6} support the presence of the $AF$\text{-}$Sm$ state.

To quantify the spatial modulation of the nematic director field in these $d=3$ morphologies, we compute the magnitudes of the bending, splay and twist orders, as outlined in Sect.~\ref{subsec:SBT}. For cylindrical morphology ($\rho=0.2$, Figs.~\ref{fig:SBT}(a)--(c)), the orders of bend and twist are significant in $\theta_2=4^\circ$ compared to $\theta_2=2^\circ$ and $6^\circ$, while the splay remains similar in all patch positions. This simultaneous enhancement of the deformations of the bend and twist suggests the stabilization of a twist-bend (TB) state at $\theta_2=4^\circ$, while the other patch configurations lack sufficient director modulation. For the planar slab morphology ($\rho=0.4$, Figs.~\ref{fig:SBT}(d)–(f)), $\theta_2=4^\circ$ similarly yields the maximum contributions of bend, splay, and twist relative to $\theta_2=2^\circ$ and $6^\circ$. However, the concurrent prominence of both twist and splay orders suggests an intermediate state with a TB and splay-bend (SB) arrangement of BC units.

%----------------------------------
\begin{figure}%[H]
\centering
\includegraphics[width=0.98\linewidth]{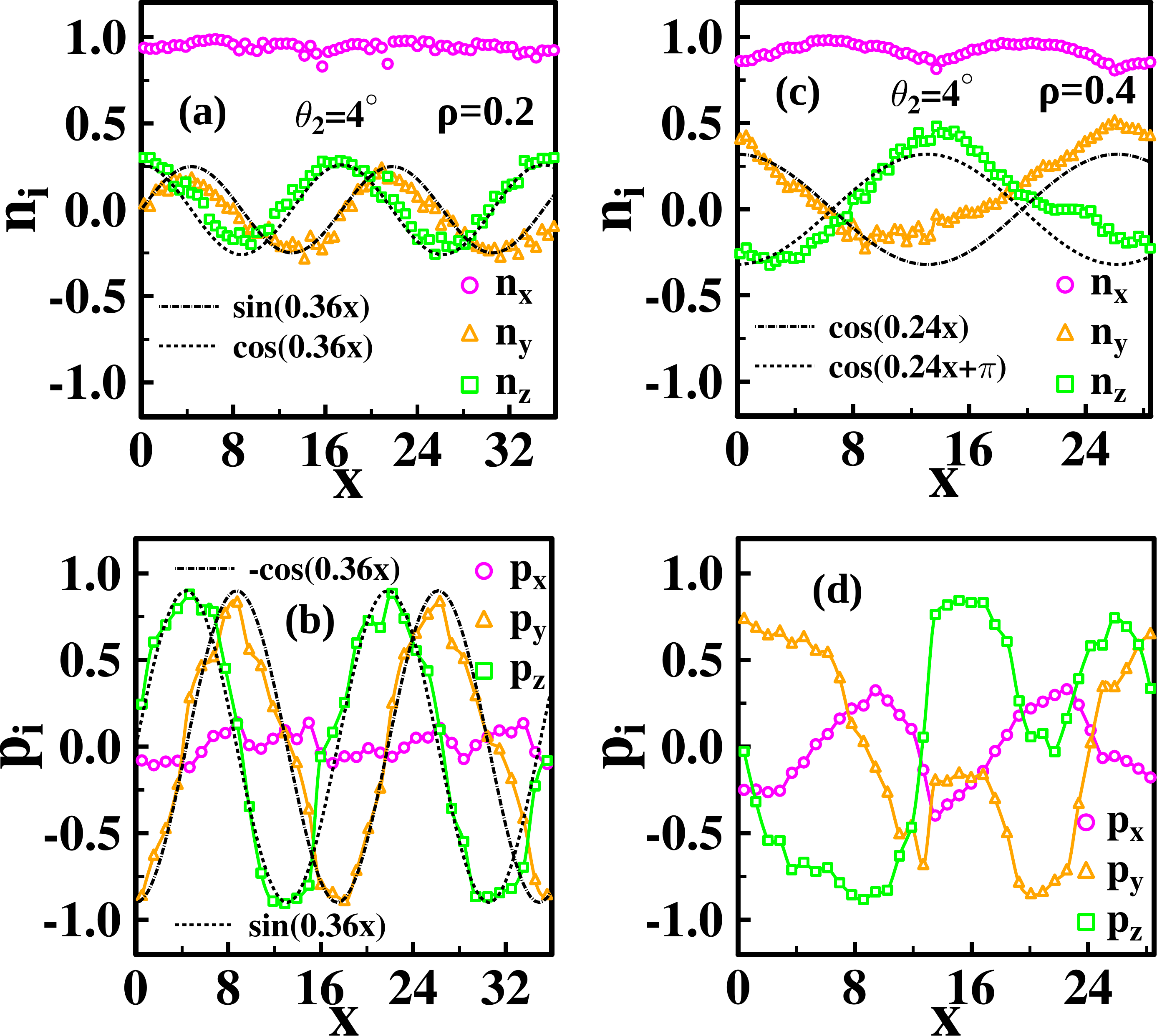}
\caption{Spatial variations of the components of the nematic director (top row) and the polar vector (bottom row) along $x$-axis for the configurations shown in Fig.~\ref{fig:3D_mor}(b) corresponding to cylindrical morphologies at $\rho=0.2$ (left column) and Fig.~\ref{fig:3D_mor}(e) corresponding to planar morphologies at $\rho = 0.4$ (right column), with $\theta_2=4^{\circ}$. The overlaid dotted lines correspond to expected functional forms for the nematic and polar fields, see related text for details.}
\label{fig:polar}
\end{figure}

%----------------------------------
\begin{figure}%[H]
\centering
\includegraphics[width=0.98\linewidth]{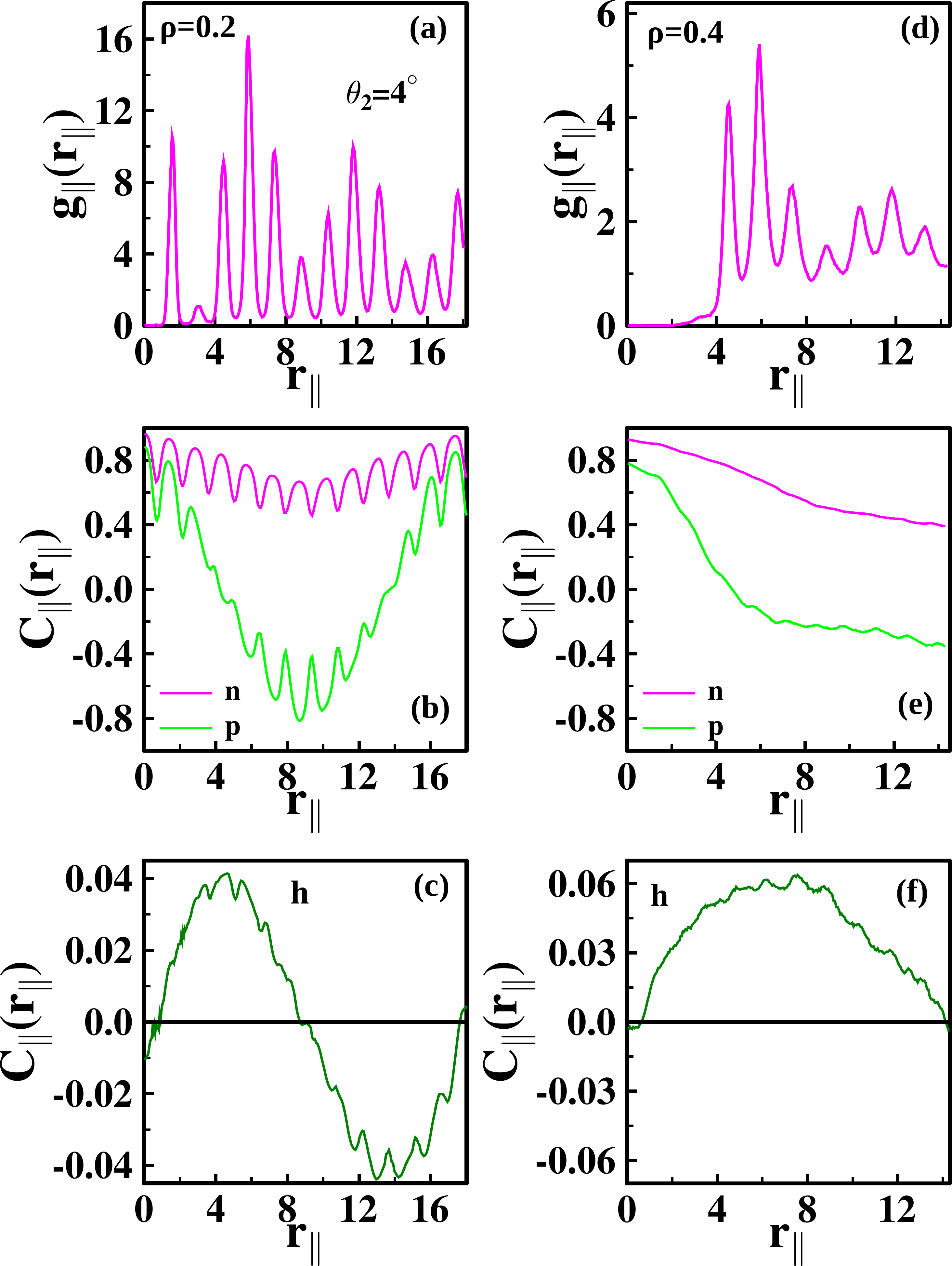}
\caption{(a)--(f) Longitudinal spatial and orientational correlation functions in $d=3$ and $\theta_2 = 4^\circ$ for cylindrical morphologies at $\rho = 0.2$ (left column) and planar morphologies at $\rho=0.4$ (right column). Panels (a) and (d) show the PCFs resolved along the local director; Panels (b) and (e) show the orientational correlations corresponding to the nematic order (magenta) and polar order (lime); Panels (c) and (f) show the correlations corresponding to the chirality parameter $h$.}
\label{fig:TB-SB}
\end{figure}

These observations are further corroborated in Fig.~\ref{fig:polar} by the evaluation of the nematic and polar order fields. For cylindrical morphology (Figs.~\ref{fig:polar}(a),(b)), the transverse field components exhibit sinusoidal modulations with phase shift $\pi/2$ [see Fig.~\ref{fig:polar}(a)], while the longitudinal components remain uniform. These observations agree with the predictions of Eqs.~(\ref{eq:n_director_0.2}) and (\ref{eq:p_polarization_0.2}) (dotted lines), consistent with the twist-bend signature. 
%[\gk{as these functions are functions of the distance I do not see the phase shift of $\pi/2$; also below}]
%{\color{magenta} The nematic and polar component profiles agree with the predictions of Eqs.~\ref{eq:n_director_0.2} and \ref{eq:p_polarization_0.2}, respectively, consistent with the characteristic signature of the TB phase.} [\gk{as these functions are functions of the distance I do not see the phase shift of $\pi/2$; also below} {\color{magenta} In Fig. 7, the nematic and polar profiles are superimposed on the data. The resulting phase shifts are $\pi/2$ at $\rho=0.2$ and $\pi$ at $\rho=0.4$, consistent with the plotted sinusoidal reference curves.}] 
In contrast, for the planar morphology (Figs.~\ref{fig:polar}(c),(d)), the parallel component displays minor oscillations, while the perpendicular components exhibit pronounced sinusoidal modulations phase-shifted by $\pi$ relative to each other [see Fig.~\ref{fig:polar}(c)], a behavior mirrored by the corresponding polar order parameters. For $\rho=0.4$, the deviations of Eqs.~(\ref{eq:n_director_0.2})–(\ref{eq:p_polarization_0.4}) point to an intermediate state between the splay-bend  ($Sm_{\text{SB}}$) and twist-bend ($Sm_{\text{TB}}$) phase.
%Despite sinusoidal variations, the nematic and polar profiles for $\rho=0.4$ do not agree with the predictions of Eqs.~\ref{eq:n_director_0.2}–\ref{eq:p_polarization_0.4}, consistent with our observation of an intermediate state between the SB and TB phases.}

We also examine the spatial correlations in the TB and SB organizations (Fig.~\ref{fig:3D_mor}(b) and Fig.~\ref{fig:3D_mor}(e)) by obtaining the CM positions (see Fig.~\ref{fig:COM_4} in the Appendix), directional PCFs (Sec.~\ref{subsec:PCF}), and longitudinal correlation profiles along the nematic, polar, and chirality directions (Sec.~\ref{subsec:LC-SB}). 
For the cylinder ($\rho=0.2$, $\theta_2=4^\circ$, Figs.~\ref{fig:TB-SB}(a)--(c)), the directional PCF confirms strong positional ordering. The longitudinal orientational correlations of the nematic, polar, and chirality fields display pronounced spatially periodic oscillations that span nearly a full twist period, with local oscillations superimposed on the global modulation confirming the stabilization of the $Sm_{\rm TB}$ phase. The directional PCF on the planar slab ($\rho=0.2$, $\theta_2=4^\circ$, Fig.~\ref{fig:TB-SB}(d)) indicates reduced positional ordering. All orientational correlations (Figs.~\ref{fig:TB-SB}(e),~\ref{fig:TB-SB}(f)) exhibit half period modulations with negligible local oscillations. These characterizations indicate the coexistence of weaker local twist and splay order. 
%[\gk{perhaps we can discuss that}]. 

%=================================
\section{Summary and conclusion}
\label{sec:summary}

We performed extensive MD simulations to investigate the hierarchical self-assembly of the mesoscopic phases in two distinct stages. The system comprises ellipsoidal particles that interact via GB potential, functionalized with attractive surface patches on opposite poles to generate a mixture of left- and right-handed monomers. Patch-patch interactions are modeled using an inverted Gaussian potential, allowing multiple patch-mediated bonds whose formation probabilities are governed by tunable interaction strengths and ranges. In the first stage, patch-specific affinities promote dimerization between oppositely handed particles, while subsequent organization into liquid crystalline mesophases in the second stage is driven by anisotropic GB interactions. The self-assembly of patchy ellipsoidal BC monomers reveals a profound sensitivity to spatial dimensionality ($d$) and particle density ($\rho$).

Exploring in $d=2$ the phase space $\alpha\text{-}\theta_2$ reveals that the patch interaction range, together with patch placement, controls the propensity to form dimers compared to asters. The patch positions further determine the angle of bend of the dimer $\gamma$ and thus give rise to different organizations in the liquid crystalline phases. Within this phase space, we observe four distinct regimes:\\  (i) {\bf Disclinated Nematic ($D_{\rm N}$)}: Characterized by long-range orientational order with short-range positional order, incomplete hexagonal packing motifs, and nearly uniform director and polar fields ($C_{\parallel}^n \simeq 0.9$, $C_{\parallel}^p \simeq 0$).\\ (ii) {\bf Splay-Bend Smectic ($Sm_{\rm SB}$)}: Features layered zig-zag arrangements with alternating nearest-neighbor staggering, exhibiting continuous director distortions with pronounced splay and bend signatures and rapidly decaying polar correlations.\\ (iii) {\bf Antiferroelectric Smectic ($AF\text{-}Sm$)}: Composed of dimer monolayers with antiparallel polar ordering between adjacent layers, marked by sharp positional peaks in $g_{\parallel}(r_{\parallel})$ and long-range antiferroelectric oscillations in the longitudinal polar correlation function ($C_{\parallel}^p$). \\(iv) {\bf Aster\text{-}Dimer Fluid}: Coexisting dimer and aster aggregate configurations.

Extending the investigation to $d=3$ reveals a robust density-driven structural hierarchy. At lower density ($\rho=0.2$), the system forms cylindrical aggregates, whereas higher density ($\rho=0.4$) promotes planar slab morphologies. Patch placement in $\theta_2 = 4^\circ$ selectively stabilizes different modulated states: cylindrical geometries support a chiral $Sm_{\rm TB}$ state, confirmed by the simultaneous prominence of bend and twist orders, transverse field modulations with a $\pi/2$ phase shift, and longitudinal correlations that span a full twist period. In contrast, planar slab geometries yield concurrent prominence in orders of bend, splay, and twist along with damped spatial correlations, identifying an intermediate regime that bridges the phases of TB and SB.

The above findings have implications for the physics of BCLCs, where asymmetry of the molecular shape and geometric frustration dictate rich mesophase behaviors \cite{Jakli2018, Selinger2022, Subert2025}. By explicitly tuning microscopic patch geometry and effective opening angles, our computational framework captures characteristic BCLC phenomena that include the spontaneous emergence of polar and antiferroelectric layer ordering ($AF\text{-}Sm$), continuous SB director distortions ($Sm_{\rm SB}$), and chiral TB modulations ($Sm_{\rm TB}$). This direct connection between microscopic monomer curvature and macroscopic soft-matter architecture illustrates how BC systems resolve packing constraints through complex director field deformations, offering a paradigm that bridges molecular design with experimental observations in banana-shaped mesogens.

Beyond fundamental soft-matter physics, the spontaneous emergence of these chiral assemblies carries a broad interdisciplinary impact.  In supramolecular chemistry, showing how directional patch-mediated interactions translate microscopic molecular asymmetry into macroscopic chirality provides a robust framework for non-covalent assembly \cite{Guo2014, Zhang2004} and chiral amplification \cite{Palmans2007}. Similarly, in materials science and advanced photonics, self-organized chiral architectures such as the $Sm_{\rm TB}$ phase feature periodic, sub-wavelength architectures that pair strongly with light \cite{Tamba2015, Ma2022}. Together, these structural and optical properties provide a practical foundation for engineering photonic metamaterials, selective optical filters, and responsive structural color coatings \cite{Boyle2017, Wang2023, Hu2025}. Ultimately, this work reveals how minimal geometric design at the single-particle level cascades into rich topological and chiral order at the mesoscale, unlocking new avenues for programmable soft matter.

%%%%%%%%%%%%%%%%%%%%%%%%%%%%%%%%%%%
\section*{Acknowledgment}
AKS and VB gratefully acknowledge the High-Performance Computing (HPC) facility at IIT Delhi for computational resources. AKS acknowledges financial support from the Science and Engineering Research Board (SERB), India, via Core Research Grant CRG/2022/004871 (awarded to VB). VB acknowledges the Department of Science and Technology (DST), India, for support through the WIDUSHI fellowship (DST/WIDUSHI-A/PM/2024/19).

%%%%%%%%%%%%%%%%%%%%%%%%%%%%%%
%\renewcommand{\thefigure}{S\arabic{figure}}
%\setcounter{figure}{0}

%%%%%%%%%%%%%%%%%%%%%%%%%%%%%%%%%%%
\section*{Appendix}

\appendix
\renewcommand{\thefigure}{A\arabic{figure}}
\setcounter{figure}{0}
% =====================

\begin{figure}[H]
\centering
\includegraphics[width=0.95\linewidth]{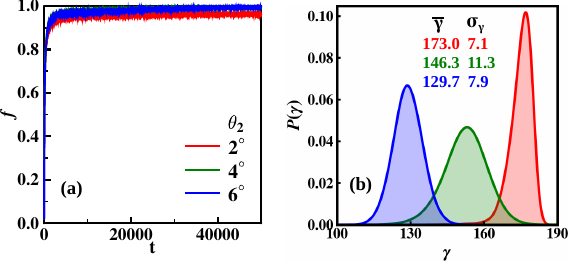}
\caption{(a) Time evolution of BC yield $f$ in $d=2$ for $\theta_2 = 2^\circ,\;4^\circ$, and $6^\circ$ with $\alpha = 0.05$ and $\epsilon_p=15$. Panel (b) shows the corresponding distributions of BC angles $P(\gamma)$ as a function of $\gamma$. The mean BC angle $\bar{\gamma}$ and the associated standard deviation $\sigma_{\gamma}$ are reported in the plot.}
\label{fig:yield}
\end{figure}

Here we present the time evolution of the BC yield $f$ for the $d=2$ BCLC phases discussed in the main text for patch positions $\theta_2=2^\circ$, $4^\circ$, and $6^\circ$ [Fig.~\ref{fig:yield}(a)]. In all cases, $f$ increases rapidly with time and subsequently reaches saturation. The initial increase in yield corresponds to the first stage of the self-assembly of the BC dimers from the ellipsoidal monomers, which proceeds on a short timescale, whereas the saturation regime is associated with the subsequent organization (structural rearrangement) of BCs. Figure~\ref{fig:yield}(b) presents the corresponding bent-angle distributions for these phases. The results show that the patch position is the primary determinant of the bending angle of the dimers. Moreover, the width of the distributions indicates appreciable flexibility in the bent angle, arising from the strengths and interaction ranges of the patch–patch attractions, as discussed in detail in our earlier work \cite{Singh2024}.

%----------------------------------

\begin{figure}[H]
\centering
\includegraphics[width=0.95\linewidth]{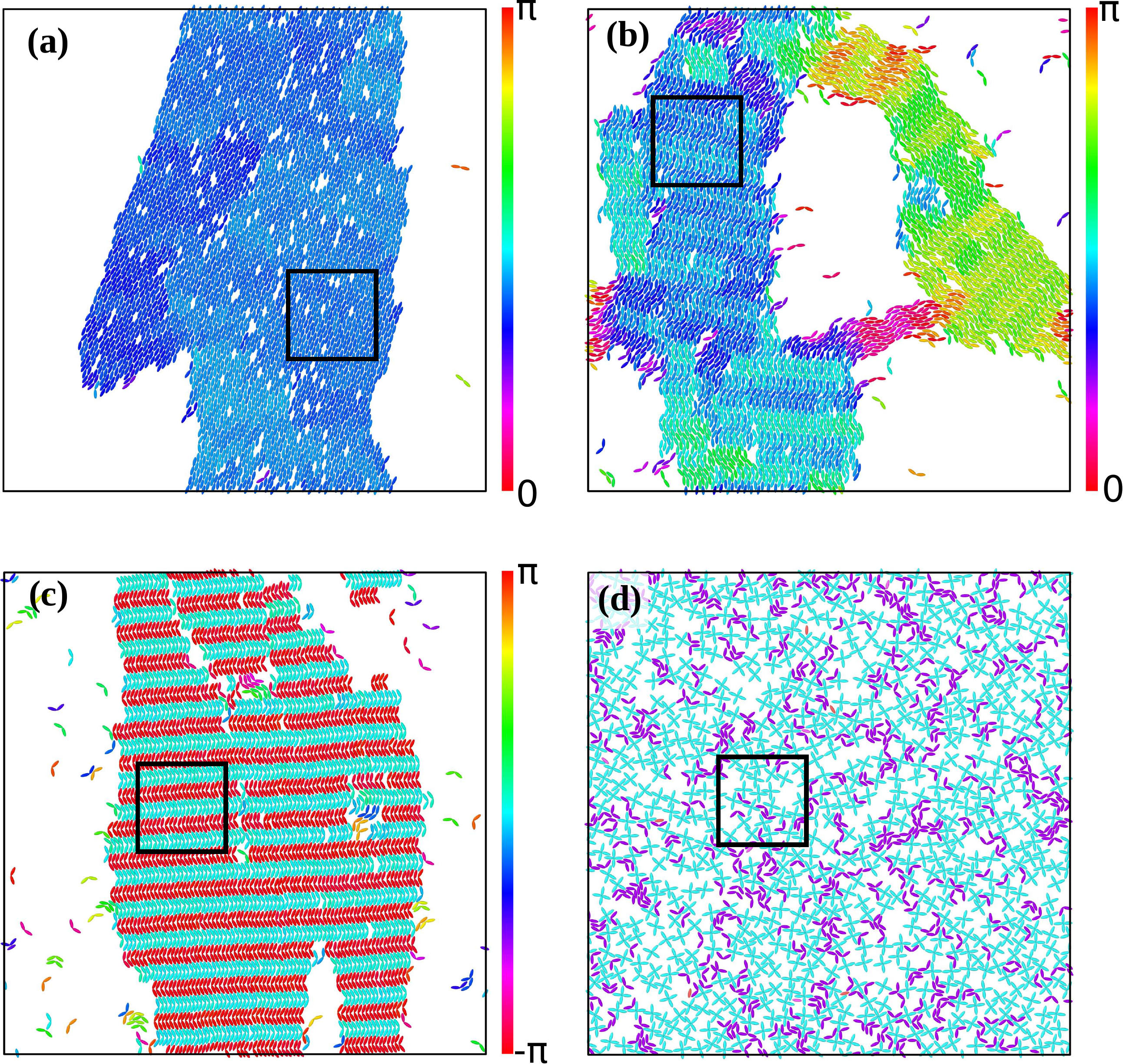}
\caption{Snapshots of the full configurations corresponding to the states presented in Figs.~\ref{fig:phase_diagram}(i)--(iv): (a) disclinated nematic $D_{\rm N}$ phase, (b) splay-bend smectic $Sm_{\rm SB}$ phase, (c) antiferroelectric smectic $AF$-$Sm$ phase, and (d) aster-dimer fluid. The dimers are color coded by the director angle $\theta_{xy}^n$ in panels (a) and (b), and by the polar angle $\theta_{xy}^p$ in panel (c). In panel (d), purple and green denote dimers and asters, respectively. The black squares indicate the regions shown in Fig.~\ref{fig:phase_diagram} of the main text.}
\label{fig:full_mor}
\end{figure}

Figure~\ref{fig:full_mor} shows the snapshots of the full configurations corresponding to the $d=2$ states presented in Figs.~\ref{fig:phase_diagram}(i)--(iv), following the same color coding for the BC dimers as in the main text. The configurations in panels (a)–(d), correspond to the $D_{\rm N}$, $Sm_{\rm SB}$, $AF$-$Sm$ phases, and the aster-dimer fluid, respectively, consisting of multiple orientationally ordered domains. The black squares indicate the regions visualized in Fig.~\ref{fig:phase_diagram} of the main text.

%----------------------------------

%----------------------------------
\begin{figure}[H]
\centering
\includegraphics[width=0.95\linewidth]{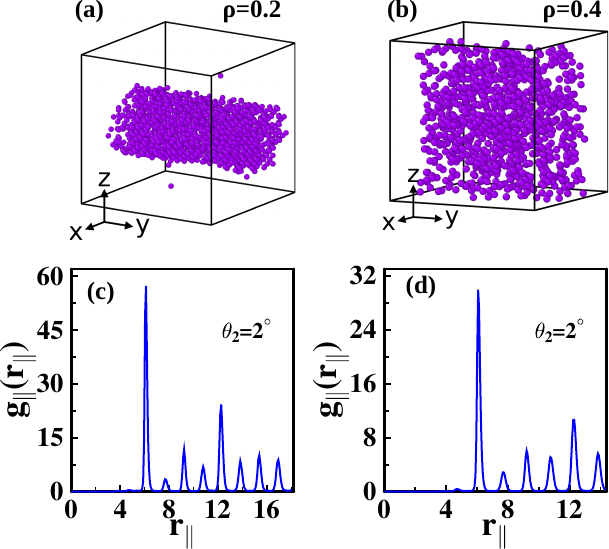}
\caption{CM configurations of the BC particles in $d=3$ for $\theta_2 = 2^\circ$ at densities (a) $\rho = 0.2$ and (b) $\rho=0.4$, with cylindrical and planar morphologies, respectively. Panels (c) and (d) show the corresponding directional PCFs $g_{\parallel}(r_{\parallel})$ at $\rho = 0.2$ and $0.4$, respectively}.
\label{fig:pcf_2}
\end{figure}

Figure~\ref{fig:pcf_2}(a) shows the spatial organization of the COMs of the BCs in $d=3$ for the cylindrical morphology at $\rho = 0.2$ for patch position $\theta_2=2^\circ$. The associated directional PCF is shown in Fig.~\ref{fig:pcf_2}(c). The presence of nearly equidistant peaks in the directional correlations indicates short-range positional order with a relatively slow decay of correlations. The CM distribution and corresponding directional PCF in $d=3$ for the planar morphology at $\rho=0.4$ are presented in Figs.~\ref{fig:pcf_2}(b) and \ref{fig:pcf_2}(d), respectively. In this case, the CM positions likewise exhibit short-range correlations; however, the correlations decay more rapidly than those in the cylindrical morphology. Collectively, these short-range positional correlations in $d=3$ are consistent with the identification of $D_{\rm N}$ phase in $d=2$.

%----------------------------------
\begin{figure}[H]
\centering
\includegraphics[width=0.9\linewidth]{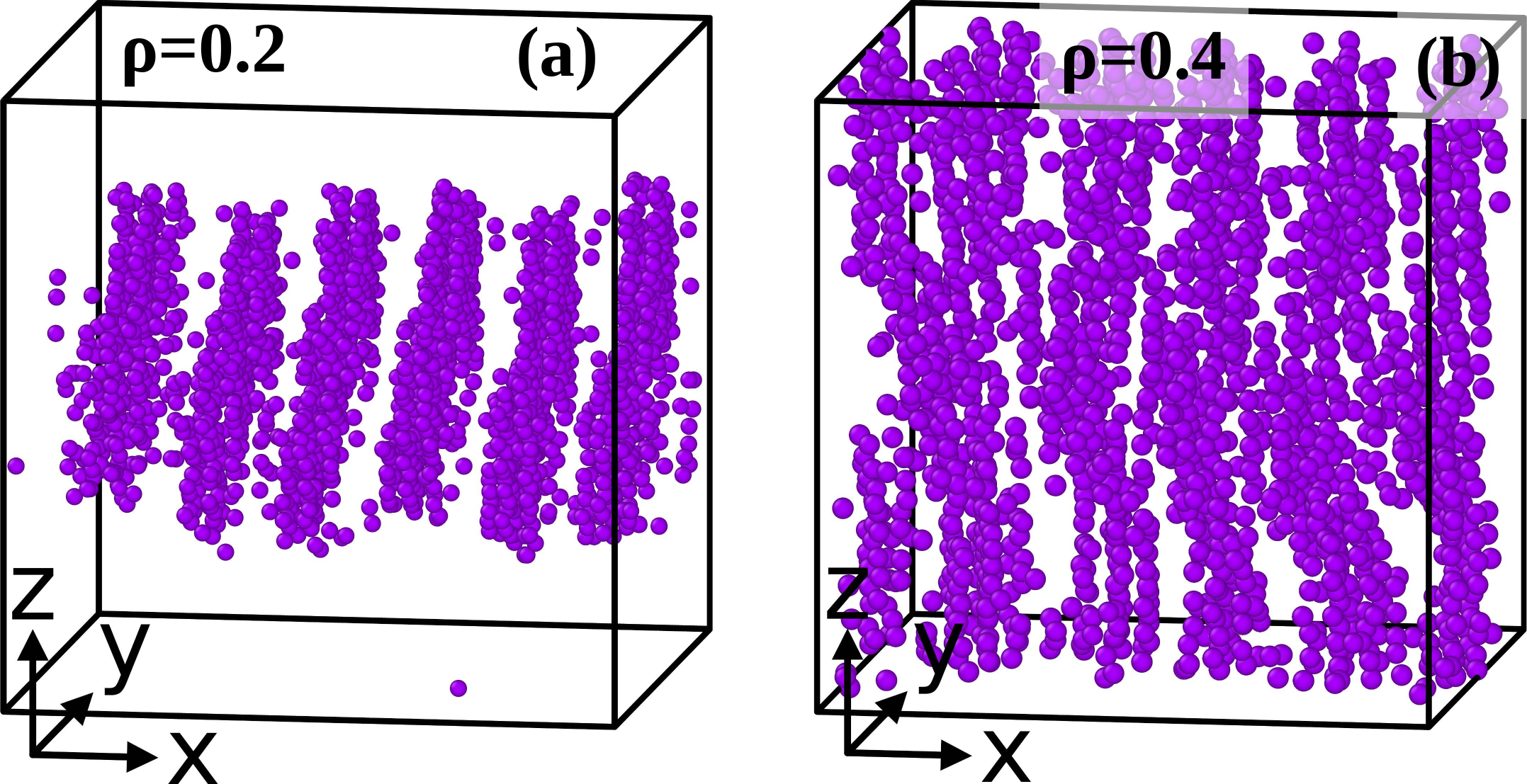}
\caption{CM configurations of the BC particles in $d=3$ for $\theta_2=4^\circ$ at densities (a) $\rho = 0.2$ and (b) $\rho = 0.4$, with cylindrical and planar morphologies, respectively.}
\label{fig:COM_4}
\end{figure}

Figure~\ref{fig:COM_4} presents the CM configurations of the BCs in $d=3$ for $\theta_2=4^\circ$ at densities (a) $\rho=0.2$ and (b) $\rho=0.4$, with cylindrical and planar droplet morphologies, respectively. In the cylindrical morphology at $\rho=0.2$, the CM density exhibits well-resolved slices oriented along the average director. The apparently wider slices are attributable to the presence of two interconnected layers, consistent with the structural features observed for the $d=2$ phases. An analogous CM organization is observed for the planar morphology at $\rho=0.4$; however, the positional correlations are less sharply defined, a trend that is quantified more clearly by the directional PCF, as discussed in the main text.

\begin{figure}[H]
\centering
\includegraphics[width=0.95\linewidth]{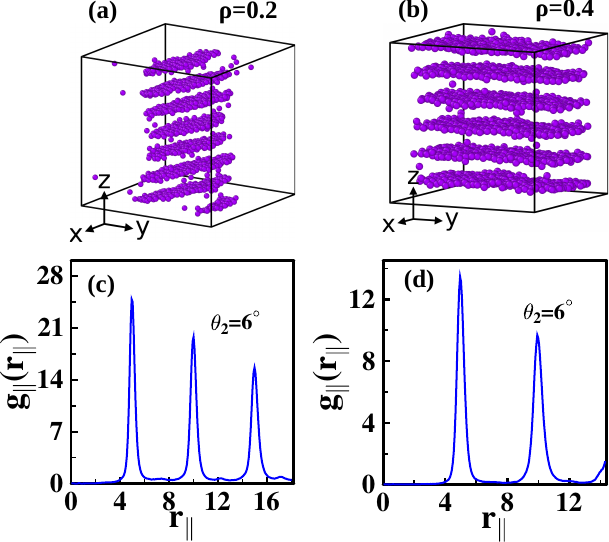}
\caption{CM configurations of the BC particles in $d=3$  for $\theta_2=6^\circ$ at densities (a) $\rho=0.2$ and (b) $\rho = 0.4$, with cylindrical and planar morphologies, respectively. Panels (c) and (d) show the associated directional PCFs $g_{\parallel}(r_{\parallel})$ at $\rho=0.2$ and $0.4$, respectively}.
\label{fig:pcf_6}
\end{figure}

Fig.~\ref{fig:pcf_6} shows the CM configurations of the BCs and the corresponding directional PCF for $\theta_2=6^\circ$ in cylindrical ($\rho=0.2$) and planar ($\rho=0.4$) droplet morphologies. In both cases, the PCF exhibits regularly spaced peaks, consistent with well-separated monolayer slices, indicating pronounced positional ordering along the director.

%----------------------------------

%%%%%%%%%%%%%%%%%%%%%%%%%%%%%%%%%
\bibliographystyle{apsrev4-1}
\bibliography{biblio.bib}

@article{Russo2009,
  title={Reversible gels of patchy particles: role of the valence},
  author={Russo, John and Tartaglia, Piero and Sciortino, Francesco},
  journal={J. Chem. Phys.},
  volume={131},
  number={1},
  pages={014504},
  year={2009},
  publisher={AIP Publishing}
}

@article{Berardi1993,
  title={Emerson, and C. Zannoni. Monte carlo investigations of a Gay-Berne liquid crystal},
  author={Berardi, Roberto and Emerson, Andrew P. J. and Zannoni, Claudio},
  journal={J. Chem. Soc. Farady Trans},
  volume={89},
  number={22},
  pages={4069--4078},
  year={1993}
}

@article{Gay1981,
  title={Modification of the overlap potential to mimic a linear site--site potential},
  author={Gay, JG and Berne, BJ},
  journal={J. Chem. Phys.},
  volume={74},
  number={6},
  pages={3316--3319},
  year={1981},
  publisher={American Institute of Physics}
}

@article{Bates1999,
  title={Computer simulation studies of anisotropic systems. XXX. The phase behavior and structure of a Gay--Berne mesogen},
  author={Bates, MA and Luckhurst, GR},
  journal={J. Chem. Phys.},
  volume={110},
  number={14},
  pages={7087--7108},
  year={1999},
  publisher={American Institute of Physics}
}

@article{Zannoni2001,
  title={Molecular design and computer simulations of novel mesophases},
  author={Zannoni, Claudio},
  journal={J. Mater. Chem.},
  volume={11},
  number={11},
  pages={2637--2646},
  year={2001},
  publisher={Royal Society of Chemistry}
}

@article{Birdi2025,
  title={Coarsening in bent-core liquid crystals: a molecular dynamics study},
  author={Birdi, Nishant and Wilding, Nigel B and Puri, Sanjay and Banerjee, Varsha},
  journal={Soft Matter},
  volume={21},
  number={23},
  pages={4606--4613},
  year={2025},
  publisher={The Royal Society of Chemistry}
}

@article{Plimpton1995,
  title={Fast parallel algorithms for short-range molecular dynamics},
  author={Plimpton, Steve},
  journal={J. Comput. Phys.},
  volume={117},
  number={1},
  pages={1--19},
  year={1995},
  publisher={Elsevier}
}

@Misc{LAMMPS,
howpublished = {LAMMPS, \url{https://lammps.sandia.gov}},
}

@article{Hoover1985,
  title={Canonical dynamics: Equilibrium phase-space distributions},
  author={Hoover, William G},
  journal={Phys. Rev. A},
  volume={31},
  number={3},
  pages={1695},
  year={1985},
  publisher={APS},
  url={https://doi.org/10.1103/PhysRevA.31.1695}
}

@book{Hoover1999,
  title={Time Reversibility, Computer Simulation, and Chaos},
  author={Hoover, William Graham},
  year={1999},
  publisher={World Scientific, Singapore}
}

@article{Andersen1983,
  title={Rattle: A “velocity” version of the shake algorithm for molecular dynamics calculations},
  author={Andersen, Hans C},
  journal={J. Comput. Phys.},
  volume={52},
  number={1},
  pages={24--34},
  year={1983},
  publisher={Elsevier}
}

@article{karner2024anisotropic,
  title={Anisotropic functionalized platelets: percolation, porosity and network properties},
  author={Karner, Carina and Bianchi, Emanuela},
  journal={Nanoscale Adv.},
  volume={6},
  number={2},
  pages={443--457},
  year={2024},
  publisher={Royal Society of Chemistry}
}

@article{Chakrabarti_2018,
  title={Programming Hierarchical Self-Assembly of Patchy Particles into Colloidal Crystals via Colloidal Molecules},
  author={Daniel Morphew and James Shaw and Christopher Avins and Dwaipayan Chakrabarti},
  journal={ACS Nano},
  volume={12},
  number={3},
  pages={2355--2364},
  year={2018}
}

@article{SmallenburgLeibler_2013,
  title={Patchy Particle Model for Vitrimers},
  author={Frank Smallenburg and Ludwik Leibler and Francesco Sciortino },
  journal={Phys. Rev. Lett.},
  volume={111},
  number={},
  pages={188002},
  year={2013}
}

@ARTICLE{Pine_2012,
   author         = {Y. Wang and Y. Wang and D.~R. Breed and V.~N. Manoharan and L. Feng and A.~D. Hollingsworth and M. Weck and D.~J. Pine},
   title          = {Colloids with valence and specific directional bonding},
   journal        = {Nature},
   volume         = {491},
   pages          = {51},
   year           = {2012}
}

@ARTICLE{Granick_2011,
    Author         = {Q. Chen and E. Diesel and J.~K. Whitmer and S.~C. Bae and E. Luijten and S. Granick},
    title           ={Triblock Colloids for Directed Self-Assembly},
    Journal        = {J. Am. Chem. Soc.},
    Volume         = {133},
    Pages          = {7725},
    Year           = {2011}
}

@Article{Pine_2020,
  author  = {Mingxin He and Johnathon P. Gales and {\'E}tienne Ducrot and Zhe Gong and Gi-Ra Yi and Stefano Sacanna and David J. Pine},
  title   = {Colloidal diamond},
  journal = {Nature},
   year = {2020},
   volume = {585},
    pages = {524--529}
  }

@Article{Liedl_2024,
  author  = {Gregor Posnjak and Xin Yin and Paul Butler and Oliver Bienek and Mihir Dass and Ian D. Sharp and Tim Liedl},
  title   = {Diamond photonic crystals assembled from DNA origami},
  journal = {Science},
   year = {2024},
   volume = {384},
    pages = {781--785}
  }

@Article{Sulc_2024,
  author  = {Hao Liu and Michael Matthies and John Russo and Lorenzo Rovigatti and Raghu Pradeep Narayanan and Thong Diep and Daniel McKeen and Oleg Gang and Nicholas Stephanopoulos and Francesco Sciortino and Hao Yan and Flavio Romano and Petr {\v S}ulc},
  title   = {Inverse design of a pyrochlore lattice of DNA origami through model-driven experiments},
  journal = {Science},
   year = {2024},
   volume = {384},
    pages = {776--781}
  }

@article{Greco2015,
  title={Entropy-driven chiral order in a system of achiral bent particles},
  author={Greco, Cristina and Ferrarini, Alberta},
  journal={Phys. Rev. Lett.},
  volume={115},
  number={14},
  pages={147801},
  year={2015},
  publisher={APS}
}

@book{De1993,
  title={The physics of liquid crystals},
  author={De Gennes, Pierre-Gilles and Prost, Jacques},
  number={83},
  year={1993},
  publisher={Oxford university press}
}

@article{Etxebarria2008,
  title={Bent-core liquid crystals in the route to functional materials},
  author={Etxebarria, Jes{\'u}s and Ros, M Blanca},
  journal={J. Mater. Chem},
  volume={18},
  number={25},
  pages={2919--2926},
  year={2008},
  publisher={Royal Society of Chemistry}
}

@article{Yang2018,
  title={Phase behaviors of colloidal analogs of bent-core liquid crystals},
  author={Yang, Yang and Pei, Hanwen and Chen, Guangdong and Webb, Kyle Thomas and Martinez-Miranda, Luz J and Lloyd, Isabel K and Lu, Zhongyuan and Liu, Kun and Nie, Zhihong},
  journal={Sci. Adv.},
  volume={4},
  number={5},
  pages={eaas8829},
  year={2018},
  publisher={American Association for the Advancement of Science}
}

@book{Frenkel2023,
  title={Understanding molecular simulation: from algorithms to applications},
  author={Frenkel, Daan and Smit, Berend},
  year={2023},
  publisher={Elsevier}
}

@article{Weis1993,
  title={Ferroelectric phases of dipolar hard spheres},
  author={Weis, Jean Jacques and Levesque, D},
  journal={Phys. Rev. E},
  volume={48},
  number={5},
  pages={3728},
  year={1993},
  publisher={APS}
}

@article{Caneda2014,
  title={Molecular aspect ratio and anchoring strength effects in a confined Gay--Berne liquid crystal},
  author={Ca{\~n}eda-Guzm{\'a}n, E and Moreno-Razo, JA and D{\'\i}az-Herrera, E and Sambriski, EJ},
  journal={Mol. Phys.},
  volume={112},
  number={8},
  pages={1149--1159},
  year={2014},
  publisher={Taylor \& Francis}
}

@Article{Bianchi2011,
author ="Bianchi, Emanuela and Kahl, Gerhard and Likos, Christos N.",
title  ="Inverse patchy colloids: from microscopic description to mesoscopic coarse-graining",
journal  ="Soft Matter",
year  ="2011",
volume  ="7",
issue  ="18",
pages  ="8313-8323",
publisher  ="The Royal Society of Chemistry",
doi  ="10.1039/C1SM05597F",
url  ="http://dx.doi.org/10.1039/C1SM05597F",
}

@article{Lubensky2002,
  title={Theory of bent-core liquid-crystal phases and phase transitions},
  author={Lubensky, TC and Radzihovsky, Leo},
  journal={Phys. Rev. E},
  volume={66},
  number={3},
  pages={031704},
  year={2002},
  publisher={APS}
}

@article{Ros2005,
  title={Banana-shaped liquid crystals: a new field to explore},
  author={Ros, M Blanca and Serrano, Jos{\'e} Luis and de La Fuente, M Rosario and Folcia, C{\'e}sar L},
  journal={J. Mater. Chem.},
  volume={15},
  number={48},
  pages={5093--5098},
  year={2005},
  publisher={Royal Society of Chemistry}
}

@article{Takezoe2006,
  title={Bent-core liquid crystals: their mysterious and attractive world},
  author={Takezoe, Hideo and Takanishi, Yoichi},
  journal={Jpn. J. Appl. Phys.},
  volume={45},
  number={2R},
  pages={597},
  year={2006},
  publisher={IOP Publishing}
}

@article{Jakli2018,
  title={Physics of liquid crystals of bent-shaped molecules},
  author={J{\'a}kli, Antal and Lavrentovich, Oleg D and Selinger, Jonathan V},
  journal={Rev. Mod. Phys.},
  volume={90},
  number={4},
  pages={045004},
  year={2018},
  publisher={APS}
}

@article{Bianchi2006PRL,
  title={Phase diagram of patchy colloids: Towards empty liquids},
  author={Bianchi, Emanuela and Largo, Julio and Tartaglia, Piero and Zaccarelli, Emanuela and Sciortino, Francesco},
  journal={Phys. Rev. Lett.},
  volume={97},
  number={16},
  pages={168301},
  year={2006},
  publisher={APS}
}

@article{Singh2023accelerated,
  title={Accelerated inertial regime in the spinodal decomposition of magnetic fluids},
  author={Singh, Anuj Kumar and Banerjee, Varsha},
  journal={Soft Matter},
  volume={19},
  number={13},
  pages={2370--2376},
  year={2023},
  publisher={Royal Society of Chemistry}
}

@article{Singh2023phase,
  title={Phase separation of a magnetic fluid: Asymptotic states and nonequilibrium kinetics},
  author={Singh, Anuj Kumar and Banerjee, Varsha},
  journal={Phys. Rev. E},
  volume={108},
  number={6},
  pages={064604},
  year={2023},
  publisher={APS}
}

@article{Singh2025,
  title={Self-assembly of dipolar crystals from magnetic colloids},
  author={Singh, Anuj Kumar and Puri, Sanjay and Banerjee, Varsha},
  journal={Phys. Rev. E},
  volume={112},
  number={1},
  pages={015420},
  year={2025},
  publisher={APS}
}

@article{Singh2024,
  title={Two-stage assembly of patchy ellipses: From bent-core particles to liquid crystal analogs},
  author={Singh, Anuj Kumar and Bupathy, Arunkumar and Thongam, Jenis and Bianchi, Emanuela and Kahl, Gerhard and Banerjee, Varsha},
  journal={J. Chem. Phys.},
  volume={161},
  number={14},
  year={2024},
  publisher={AIP Publishing}
}

@incollection{Meyer1976,
  author    = {Robert B. Meyer},
  title     = {Structural Problems in Liquid Crystal Physics},
  booktitle = {Molecular Fluids},
  editor    = {R. Balian and G. Weill},
  series    = {Les Houches Summer School in Theoretical Physics},
  year      = {1976},
  pages     = {271--343},
  publisher = {Gordon and Breach},
  address   = {New York}
}

@article{Dozov2001,
  title={On the spontaneous symmetry breaking in the mesophases of achiral banana-shaped molecules},
  author={Dozov, I},
  journal={Europhys. Lett.},
  volume={56},
  number={2},
  pages={247--253},
  year={2001}
}

@article{Szmigielski2023,
  title={Theoretical models of modulated nematic phases},
  author={Szmigielski, Micha{\l}},
  journal={Soft Matter},
  volume={19},
  number={15},
  pages={2675--2704},
  year={2023},
  publisher={Royal Society of Chemistry}
}

@article{Shamid2013,
  title={Statistical mechanics of bend flexoelectricity and the twist-bend phase in bent-core liquid crystals},
  author={Shamid, Shaikh M and Dhakal, Subas and Selinger, Jonathan V},
  journal={Phys Rev E Stat Nonlin Soft Matter Phys.},
  volume={87},
  number={5},
  pages={052503},
  year={2013},
  publisher={APS}
}

@article{Harden2006,
  title={Giant flexoelectricity of bent-core nematic liquid crystals},
  author={Harden, John and Mbanga, Badel and {\'E}ber, Nandor and Fodor-Csorba, Katalin and Sprunt, Samuel and Gleeson, James T and Jakli, Antal},
  journal={Phys. Rev. Lett.},
  volume={97},
  number={15},
  pages={157802},
  year={2006},
  publisher={APS}
}

@article{Harden2008,
  title={Converse flexoelectric effect in a bent-core nematic liquid crystal},
  author={Harden, John and Teeling, R and Gleeson, Jim T and Sprunt, S and Jakli, Antal},
  journal={Phys Rev E Stat Nonlin Soft Matter Phys.},
  volume={78},
  number={3},
  pages={031702},
  year={2008},
  publisher={APS}
}

@article{Douglas2009,
  title={Self-assembly of DNA into nanoscale three-dimensional shapes},
  author={Douglas, Shawn M and Dietz, Hendrik and Liedl, Tim and H{\"o}gberg, Bj{\"o}rn and Graf, Franziska and Shih, William M},
  journal={Nature},
  volume={459},
  number={7245},
  pages={414--418},
  year={2009},
  publisher={Nature Publishing Group UK London}
}

@article{Fleming1999,
  title={Three-dimensional photonic crystal with a stop band from 1.35 to 1.95 $\mu$ m},
  author={Fleming, JG and Lin, Shawn-Yu},
  journal={Opt. Lett.},
  volume={24},
  number={1},
  pages={49--51},
  year={1999},
  publisher={Optical Society of America}
}

@article{Bisoyi2022,
author = {Bisoyi, Hari Krishna and Li, Quan},
title = {Liquid Crystals: Versatile Self-Organized Smart Soft Materials},
journal = {Chem. Rev.},
volume = {122},
number = {5},
pages = {4887-4926},
year = {2022},
doi = {10.1021/acs.chemrev.1c00761}
}

@article{Rey2002,
   author = "Rey, Alejandro D. and Denn, Morton M.",
   title = "DYNAMICAL
PHENOMENA IN
LIQUID-CRYSTALLINE
MATERIALS", 
   journal= "Annu. Rev. Fluid Mech.",
   year = "2002",
   volume = "34",
   number = "Volume 34, 2002",
   pages = "233-266",
   doi = "https://doi.org/10.1146/annurev.fluid.34.082401.191847",
   url = "https://www.annualreviews.org/content/journals/10.1146/annurev.fluid.34.082401.191847",
   publisher = "Annual Reviews",
   issn = "1545-4479",
   type = "Journal Article"
  }

@book{khoo2022,
  title={Liquid Crystals},
  author={Khoo, I.C.},
  isbn={9781119705796},
  lccn={2021038546},
  series={Wiley Series in Pure and Applied Optics},
  url={https://books.google.co.jp/books?id=GDxZEAAAQBAJ},
  year={2022},
  publisher={Wiley}
}

@article{Kubala2022,
  title={In silico study of liquid crystalline phases formed by bent-shaped molecules with excluded volume type interactions},
  author={Kubala, Piotr and Tomczyk, Wojciech and Cie{\'s}la, Micha{\l}},
  journal={J. Mol. Liq.},
  volume={367},
  pages={120156},
  year={2022},
  publisher={Elsevier}
}

@article{Stone1978,
  title={The description of bimolecular potentials, forces and torques: the S and V function expansions},
  author={Stone, AJ},
  journal={Mol. Phys.},
  volume={36},
  number={1},
  pages={241--256},
  year={1978},
  publisher={Taylor \& Francis}
}

@book{HansenMcDonald2013,
  author    = {Hansen, Jean-Pierre and McDonald, Ian R.},
  title     = {Theory of Simple Liquids: With Applications to Soft Matter},
  edition   = {4},
  publisher = {Academic Press},
  year      = {2013},
  isbn      = {9780123870322}
}

@article{Bergquist2017,
  title={An Optically Isotropic Antiferroelectric Liquid Crystal (OI-AFLC) Display Mode Operating over a Wide Temperature Range using Ternary Bent-Core Liquid Crystal Mixtures},
  author={Bergquist, Leah and Zhang, Cuiyu and Ribeiro de Almeida, Roberta R and Pellegrene, Brittany and Salamonczyk, Miroslaw and Kim, Matthew and Hwang, Jung-Im and Kim, Kyeong-Jin and Lee, Joun-Ho and J{\'a}kli, Antal and others},
  journal={ChemistryOpen},
  volume={6},
  number={2},
  pages={196--200},
  year={2017},
  publisher={Wiley Online Library}
}

@article{Weissflog2005,
  title={Field-induced inversion of chirality in SmCPA phases of new achiral bent-core mesogens},
  author={Weissflog, Wolfgang and Dunemann, Ulrike and Schr{\"o}der, Martin W and Diele, Siegmar and Pelzl, Gerhard and Kresse, Horst and Grande, Siegbert},
  journal={J. Mater. Chem.},
  volume={15},
  number={9},
  pages={939--946},
  year={2005},
  publisher={The Royal Society of Chemistry}
}

@article{Gortz2010,
  title={Chiral resolution in bent-core nematic liquid crystals},
  author={G{\"o}rtz, Verena},
  journal={Liq. Cryst. Today},
  volume={19},
  number={2},
  pages={37--48},
  year={2010},
  publisher={Taylor \& Francis}
}

@article{Tschierske2018,
  title={Mirror symmetry breaking in liquids and liquid crystals},
  author={Tschierske, Carsten},
  journal={Liq. Cryst.},
  volume={45},
  number={13-15},
  pages={2221--2252},
  year={2018},
  publisher={Taylor \& Francis}
}

@article{Sang2022,
  title={Hierarchical self-assembly into chiral nanostructures},
  author={Sang, Yutao and Liu, Minghua},
  journal={Chem. Sci.},
  volume={13},
  number={3},
  pages={633--656},
  year={2022},
  publisher={The Royal Society of Chemistry}
}

@article{Borshch2013,
  title={Nematic twist-bend phase with nanoscale modulation of molecular orientation},
  author={Borshch, Volodymyr and Kim, Y-K and Xiang, Jie and Gao, Min and J{\'a}kli, Antal and Panov, Vitaly P and Vij, Jagdish K and Imrie, Corrie T and Tamba, Maria-Gabriela and Mehl, Georg H and others},
  journal={Nat. Commun.},
  volume={4},
  number={1},
  pages={2635},
  year={2013},
  publisher={Nature Publishing Group UK London}
}

@article{Bianchi2006,
  title={Phase diagram of patchy colloids: Towards empty liquids},
  author={Bianchi, Emanuela and Largo, Julio and Tartaglia, Piero and Zaccarelli, Emanuela and Sciortino, Francesco},
  journal={Phys. Rev. Lett.},
  volume={97},
  number={16},
  pages={168301},
  year={2006},
  publisher={APS}
}

@article{Wang2012,
  title={Colloids with valence and specific directional bonding},
  author={Wang, Yufeng and Wang, Yu and Breed, Dana R and Manoharan, Vinothan N and Feng, Lang and Hollingsworth, Andrew D and Weck, Marcus and Pine, David J},
  journal={Nature},
  volume={491},
  number={7422},
  pages={51--55},
  year={2012},
  publisher={Nature Publishing Group UK London}
}

@article{Selinger2021,
  title={Geometry and mechanics of disclination lines in 3D nematic liquid crystals},
  author={Long, Cheng and Tang, Xingzhou and Selinger, Robin LB and Selinger, Jonathan V},
  journal={Soft Matter},
  volume={17},
  number={8},
  pages={2265--2278},
  year={2021},
  publisher={The Royal Society of Chemistry}
}

@article{Binysh2020,
  title={Geometry of bend: singular lines and defects in twist-bend nematics},
  author={Binysh, Jack and Pollard, Joseph and Alexander, Gareth P},
  journal={Phys. Rev. Lett.},
  volume={125},
  number={4},
  pages={047801},
  year={2020},
  publisher={APS}
}

@article{Li2020colloidal,
  title={Colloidal molecules and patchy particles: Complementary concepts, synthesis and self-assembly},
  author={Li, Weiya and Palis, Herv{\'e} and M{\'e}rindol, R{\'e}mi and Majimel, J{\'e}r{\^o}me and Ravaine, Serge and Duguet, Etienne},
  journal={Chem. Soc. Rev.},
  volume={49},
  number={6},
  pages={1955--1976},
  year={2020},
  publisher={The Royal Society of Chemistry}
}

@article{Gleeson2014,
  title={The nematic phases of bent-core liquid crystals},
  author={Gleeson, Helen F and Kaur, Sarabjot and G{\"o}rtz, Verena and Belaissaoui, Abdel and Cowling, Stephen and Goodby, John W},
  journal={ChemPhysChem},
  volume={15},
  number={7},
  pages={1251--1260},
  year={2014},
  publisher={Wiley Online Library}
}

@article{Longa2009,
  title={Chiral symmetry breaking in bent-core liquid crystals},
  author={Longa, Lech and Paj{k{a}}k, Grzegorz and Wydro, Thomas},
  journal={Phys Rev E Stat Nonlin Soft Matter Phys},
  volume={79},
  number={4},
  pages={040701},
  year={2009},
  publisher={APS}
}

@article{Selinger2022,
  title={Director deformations, geometric frustration, and modulated phases in liquid crystals},
  author={Selinger, Jonathan V},
  journal={Annu. Rev. Condens. Matter Phys.},
  volume={13},
  number={1},
  pages={49--71},
  year={2022},
  publisher={Annual Reviews}
}

@article{Subert2025,
  title={Hierarchical self-assembly of simple hard polyhedra into complex mesophases},
  author={Subert, Rodolfo and Dijkstra, Marjolein},
  journal={Nat. Commun.},
  volume={16},
  number={1},
  pages={10887},
  year={2025},
  publisher={Nature Publishing Group UK, London}
}

@article{Guo2014,
  title={Predictive supracolloidal helices from patchy particles},
  author={Guo, Ruohai and Mao, Jian and Xie, Xu-Ming and Yan, Li-Tang},
  journal={Sci. Rep.},
  volume={4},
  number={1},
  pages={7021},
  year={2014},
  publisher={Nature Publishing Group UK, London}
}

@article{Zhang2004,
  title={Self-Assembly of Patchy Particles.},
  author={Zhenli Zhang and Sharon C. Glotzer},
  journal={Nano letters},
  year={2004},
  volume={4 8},
  pages={ 1407-1413},
  url={https://api.semanticscholar.org/CorpusID:9178830}
}

@article{Palmans2007,
  title={Amplification of chirality in dynamic supramolecular aggregates},
  author={Palmans, Anja RA and Meijer, E emsp14W},
  journal={Angew. Chem. Int. Ed.},
  volume={46},
  number={47},
  pages={8948--8968},
  year={2007},
  publisher={Wiley Online Library}
}

@article{Tamba2015,
  title={A fibre forming smectic twist--bent liquid crystalline phase},
  author={Tamba, MG and Salili, SM and Zhang, C and J{\'a}kli, A and Mehl, GH and Stannarius, R and Eremin, A},
  journal={RSC Adv.},
  volume={5},
  number={15},
  pages={11207--11211},
  year={2015},
  publisher={The Royal Society of Chemistry}
}

@article{Ma2022,
  title={Self-assembled liquid crystal architectures for soft matter photonics},
  author={Ma, Ling-Ling and Li, Chao-Yi and Pan, Jin-Tao and Ji, Yue-E and Jiang, Chang and Zheng, Ren and Wang, Ze-Yu and Wang, Yu and Li, Bing-Xiang and Lu, Yan-Qing},
  journal={Light: Sci. Appl.},
  volume={11},
  number={1},
  pages={270},
  year={2022},
  publisher={Nature Publishing Group UK, London}
}

@article{Wang2023,
  title={Structural color generation: from layered thin films to optical metasurfaces},
  author={Wang, Danyan and Liu, Zeyang and Wang, Haozhu and Li, Moxin and Guo, L Jay and Zhang, Cheng},
  journal={Nanophotonics},
  volume={12},
  number={6},
  pages={1019--1081},
  year={2023},
  publisher={De Gruyter}
}

@article{Hu2025,
  title={Photonic meta-crystals},
  author={Hu, Shengyu and Li, Pengyu and Chen, Hong and Guo, Zhiwei},
  journal={Microstructures},
  volume={5},
  number={4},
  pages={N--A},
  year={2025},
  publisher={OAE Publishing Inc.}
}

@article{Boyle2017,
  title={Structural color for additive manufacturing: 3D-printed photonic crystals from block copolymers},
  author={Boyle, Bret M and French, Tracy A and Pearson, Ryan M and McCarthy, Blaine G and Miyake, Garret M},
  journal={ACS nano},
  volume={11},
  number={3},
  pages={3052},
  year={2017}
}

@article{Zaluzhnyy2022,
  title={Angular structure factor of the hexatic-B liquid crystals: bridging theory and experiment},
  author={Zaluzhnyy, Ivan A and Kurta, Ruslan and Sprung, Michael and Vartanyants, Ivan A and Ostrovskii, Boris I},
  journal={Soft matter},
  volume={18},
  number={4},
  pages={783--792},
  year={2022},
  publisher={The Royal Society of Chemistry}
}

@article{Keim2007,
  title={Frank’s constant in the hexatic phase},
  author={Keim, Peter and Maret, Georg and von Gr{\"u}nberg, Hans-Hennig},
  journal={Phys. Rev. E},
  volume={75},
  number={3},
  pages={031402},
  year={2007},
  publisher={APS}
}

%----------------------------------
%\begin{figure*}%[H]
%\centering
%\includegraphics[width=0.95\linewidth]{Figures/2D_temp_mor.pdf}
%\caption{Presented the temperature dependence of two-dimensional morphologies. The top row shows the morphologies at (a) $\theta_2=2$, (b) $\theta_2=4$, and (c) $\theta_2=6$ for temperature $T=1.5$. The bottom row presents the corresponding morphologies (d)–(f) at $T=0.9$. Morphologies in the first column are color-coded by the nematic orientation angle $\theta^n$, whereas those in the second and third columns are color-coded by the polar orientation angle $\theta^p$.}
%\label{fig:2d_temp_mor}
%\end{figure*}

\end{document}